\documentclass[12pt]{article}
\usepackage[margin=1.0in]{geometry}
\pdfoutput=1

\DeclareUnicodeCharacter{2212}{-} \DeclareUnicodeCharacter{FB01}{-} \DeclareUnicodeCharacter{FB02}{-}

\usepackage[normalem]{ulem} 

\usepackage{amsmath}
\usepackage{amsfonts}
\usepackage{amssymb}
\usepackage{bm, bbm} 
\usepackage{bbold}
\usepackage{subcaption}
\usepackage{graphicx}
\usepackage{xcolor}
\usepackage[linktocpage=true,breaklinks=true]{hyperref}
\usepackage{ascmac}
\usepackage{cleveref}
\usepackage{cite}
\usepackage{comment}
\usepackage{multirow}
\usepackage{tikz}
\usetikzlibrary{shapes.geometric, arrows.meta, positioning,decorations.pathreplacing}
\usepackage[T1]{fontenc}
\usepackage[utf8]{inputenc}
\usepackage[greek,english]{babel}
\usepackage{ytableau} 

\numberwithin{equation}{section}

\ytableausetup{smalltableaux}

\newcommand{\be}{\begin{equation}}
\newcommand{\ee}{\end{equation}}

\usepackage{xcolor}
\usepackage{bm}
\usepackage{titling}
\usepackage{tikz}
\usetikzlibrary{calc}

\def\bea{\begin{eqnarray}}
\def\eea{\end{eqnarray}}

\newcommand{\fr}{\frac}
\newcommand{\vev}[1]{\langle #1 \rangle}
\DeclareMathOperator{\diag}{diag}

\title{
Alice and center strings in Lazarides–Shafi axion models
}

\author{Muneto Nitta${}^{1,2,3}$, Motoo Suzuki${}^{4}$, and Ryo Yokokura${}^{1,2}$\\[10pt]
{\small\it ${}^1$ Department of Physics, Keio University, 4-1-1 Hiyoshi, Yokohama, Kanagawa 223-8521, Japan}\\
{\small\it ${}^2$ Research and Education Center for Natural Sciences, Keio University,}\\
{\small\it  4-1-1 Hiyoshi, Yokohama, Kanagawa 223-8521, Japan}\\
{\small\it ${}^3$ International Institute for Sustainability with Knotted Chiral Meta Matter (WPI-SKCM$^2$),}\\
{\small\it Hiroshima University, 1-3-1 Kagamiyama, Higashi-Hiroshima, Hiroshima 739-8531, Japan}\\
{\small\it ${}^4$ 
William I. Fine Theoretical Physics Institute, School of Physics and Astronomy,}\\
{\small\it University of Minnesota, Minneapolis, Minnesota 55455, USA}
}

\begin{document}

\maketitle


\begin{abstract}

We show that Alice strings are essential to a complete assessment
of the Lazarides--Shafi mechanism in $SU(N)$ axion models with a
two-index symmetric Peccei--Quinn field.
The mechanism identifies apparently distinct axion vacua through
gauge transformations.
Previous studies have emphasized either center strings, whose
winding closes through a gauge-group center element, or Alice
strings, whose winding closes through a noncentral transformation
acting nontrivially on the unHiggsed gauge generators.
We show that both configurations coexist in the same model and
must be considered together to understand its implications for
the axion domain wall problem.
We determine the winding structure for general $N$ and analyze
explicit string configurations for $N=3$ and $N=4$.
Alice strings realize the minimal Peccei--Quinn winding $1/N$,
corresponding to a unit winding of the QCD axion phase.
By contrast, the smallest center-string winding is $1/N$ for
odd $N$ and $2/N$ for even $N$.
We identify possible splitting channels of higher-winding strings
and show that long-range interactions favor the separation of
the daughter strings.
If these channels operate efficiently, the resulting strings
would each carry a single QCD domain wall, providing a possible
route to the decay of the string--wall network even for even $N$.
Our results demonstrate that incomplete vacuum identification
by the gauge-group center does not, by itself, imply the failure
of the Lazarides--Shafi mechanism.

\end{abstract}

\newpage
\setcounter{footnote}{0}%
\renewcommand{\thefootnote}{$*$\arabic{footnote}}%
\tableofcontents
\newpage

\section{Introduction}

The axion domain wall problem is a major obstacle to
post-inflationary axion cosmology.
The Peccei--Quinn (PQ) mechanism~\cite{Peccei:1977hh,Peccei:1977ur}
provides a dynamical solution to the strong CP problem and predicts
a pseudo-Nambu--Goldstone boson, the
axion~\cite{Weinberg:1977ma,Wilczek:1977pj}.
When the PQ symmetry is spontaneously broken after inflation,
axion strings form in the early Universe
(see, e.g., Refs.~\cite{Kawasaki:2013ae,DiLuzio:2020wdo}
for reviews).
As the axion potential develops through QCD dynamics, domain walls
become attached to these strings.
If a string is attached to multiple domain walls, the resulting
string--wall network can persist and eventually dominate the
energy density of the Universe, in conflict with standard
cosmology~\cite{Zeldovich:1974uw}.
One possible solution is to introduce an explicit PQ-breaking
bias that lifts the degeneracy among the axion vacua and drives
the network to collapse~\cite{Sikivie:1982qv,Hiramatsu:2010yn,Hiramatsu:2012sc}.

The Lazarides--Shafi mechanism~\cite{Lazarides:1982tw} offers
an alternative: an additional gauge symmetry identifies apparently
distinct axion vacua.%
\footnote{
The formation and cosmological evolution of domain walls bounded
by strings have been studied in
Refs.~\cite{Kibble:1982ae,Vilenkin:1982ks,Kibble:1982dd,Everett:1982nm}.
Related string--wall configurations have also been studied in
superfluid $^3$He~\cite{Makinen:2018ltj,Volovik:2020zqc,Volovik:2019goo}.
}
In its original formulation, this identification is realized
through the center of the gauge group.
Gauge equivalence of the vacua, however, does not ensure that every string is attached to only one domain wall.
Strings with larger winding may also form, and the viability
of the mechanism depends on whether such strings survive
or split into strings carrying a single wall.
Indeed, simulations of a realization with an additional $U(1)$
gauge symmetry have found potentially dangerous strings
persisting in a network dominated by harmless
configurations~\cite{Hiramatsu:2019tua,Hiramatsu:2020zlp}.%
\footnote{
Longer simulations are required to determine the ultimate fate
of the string--wall network in this scenario.
}
Thus, understanding the allowed string configurations and their
dynamics is essential to assessing the mechanism.

In non-Abelian models, the gauge transformation that closes
the winding of a string need not belong to the center of the
gauge group.
This motivates a distinction between \emph{center strings}
and \emph{Alice strings}.%
\footnote{
For reviews of non-Abelian vortices and related topological
solitons in gauge theories, see
Refs.~\cite{Eto:2006pg,Shifman:2007ce,Eto:2013hoa}.
}
For a center string, the PQ rotation is accompanied by a
continuous gauge transformation whose endpoint is a center
element; their combined action returns the scalar field
to its initial value.
For an Alice string, the gauge path instead ends at a
noncentral element whose conjugation acts nontrivially on
the unHiggsed gauge generators.
Consequently, transporting a particle around an Alice string
can change its charge under the unHiggsed gauge symmetry;
in the simplest case, the charge changes sign.
Both types of strings have been invoked in discussions of
the Lazarides--Shafi mechanism, but they can carry different
PQ windings in general and therefore have different implications for
domain wall attachment.

Previous studies of non-Abelian realizations have emphasized
these configurations in different settings.
In an $SU(2)$ model, Alice strings have been proposed as a
way to resolve the domain wall
problem~\cite{Sato:2018nqy,Chatterjee:2019rch}.%
\footnote{
See Appendix~\ref{app:alice} for a review of the original
Alice string~\cite{Schwarz:1982ec} in an $SO(3)$ gauge theory.
}
Center strings have also been studied in an $SU(N)$ axion
model with a two-index symmetric PQ
field~\cite{Lu:2023ayc}, originally proposed in
Ref.~\cite{Ardu:2020qmo}.
For $SU(3)$, non-Abelian Alice strings were found in the context
of dense QCD~\cite{Fujimoto:2020dsa,Fujimoto:2021bes,Fujimoto:2021wsr},
but were not identified in the previous studies of the axion
model~\cite{Ardu:2020qmo,Lu:2023ayc,Suzuki:2026xvf}.
For even $N$, the center of $SU(N)$ does not identify all
of the axion vacua in this model, leading previous work to
conclude that the domain wall problem remains unresolved.
This conclusion motivates examining whether Alice strings
provide additional vacuum identifications and alter the
possible evolution of the string--wall network.

In this paper, we analyze Alice and center strings within
the same $SU(N)$ model.
We determine its vacuum manifold and show that Alice strings
realize the minimal PQ winding $1/N$ for both odd and even $N$.
By contrast, the smallest positive center-string winding is
$1/N$ for odd $N$ and $2/N$ for even $N$.
For the QCD anomaly coefficient $N$ considered here, a minimal
Alice string carries one unit of QCD axion winding for any $N$.
A minimal center string carries one unit for odd $N$ and two
units for even $N$.
Thus, even when the center alone does not identify all
axion vacua, the model admits Alice strings carrying
a single unit of QCD axion winding.

We analyze configurations for $N=3$ and $N=4$,
derive their radial profile equations and leading logarithmic
tensions, and identify possible splitting channels consistent
with the asymptotic scalar and gauge fields.
In particular, we construct a candidate channel in which
an $SU(4)$ center string splits into two Alice strings,
each carrying the minimal winding.
The long-range interaction between the daughter strings
is repulsive and favors their separation.
This energetic preference does not establish a dynamical
instability of the parent string, since short-range
interactions and the core structure may produce a barrier
to splitting.
If splitting proceeds efficiently, however, the resulting
strings would each carry a single QCD domain wall, providing
a possible route to the disappearance of the string--wall
network.
Our results therefore show that incomplete vacuum
identification by the center alone is insufficient to
establish the failure of the Lazarides--Shafi mechanism.

The paper is organized as follows.
In Sec.~\ref{sec:SU2}, we review the $SU(2)$ model and its
Alice string solutions to illustrate the vacuum identification.
In Sec.~\ref{sec:SUN}, we formulate the $SU(N)$ model for
general $N$ and determine its vacuum manifold and minimal winding.
We then specialize to the $SU(3)$ and $SU(4)$ models in
Secs.~\ref{sec:SU3} and~\ref{sec:SU4}, respectively, where we
analyze explicit configurations, tensions, and possible
splitting channels.
Finally, we summarize our findings and discuss the remaining
questions in Sec.~\ref{sec:conclusions}.
In Appendix~\ref{app:alice}, we review the original Alice string in an $SO(3)$
gauge theory.
Appendix~\ref{app:profile} derives the radial profile equations and gives the
boundary conditions for the string configurations in the $SU(3)$
and $SU(4)$ models.
In Appendix~\ref{app:interaction}, we derive the leading long-range interaction
between well-separated strings due to the PQ phase gradients.

\section{Warm-up: Alice strings in the $SU(2)$ model}
\label{sec:SU2}

We consider an $SU(2)$ gauge theory with a complex scalar field $\Phi$ transforming in the adjoint representation of $SU(2)$, 
which is equivalent to the rank-two symmetric representation
for $SU(2)$ (see Appendix A of Ref.~\cite{Nitta:2020ggi} for an explicit correspondence).
This model was studied in Refs.~\cite{Sato:2018nqy,Chatterjee:2019rch} as a simple concrete realization of the Lazarides--Shafi mechanism with an Alice string. 
Originally, a global analogue of this model with a global $SU(2)$ symmetry
was first found to admit a global Alice string 
\cite{Leonhardt:2000km,Ruostekoski:2003qx}.
Then, a local Alice string was found in a model with 
both local $U(1)$ and $SU(2)$ symmetries
\cite{Chatterjee:2017jsi,Chatterjee:2017hya,Chatterjee:2019zwx,Nitta:2020ggi}.
Here, we review this model as a warm-up before discussing the more complicated $SU(N)$ models with $N>2$.

We consider the most general renormalizable potential respecting a global $U(1)_{\rm PQ}$ symmetry, $\Phi\to \Phi e^{i\alpha}$ with $e^{i\alpha}\in U(1)_{\rm PQ}$,
which is given by
\begin{align}
    V=-m^2 {\rm tr}(\Phi \Phi^\dagger)
    +\lambda \left[{\rm tr}(\Phi\Phi^\dagger)\right]^2
    +\lambda'{\rm tr}(\Phi\Phi^\dagger\Phi\Phi^\dagger),
\end{align}
where $m$ is a mass parameter, and $\lambda,~\lambda'$ are dimensionless coefficients.
There is the identity $
   {\rm tr}(\Phi\Phi^\dagger\Phi\Phi^\dagger)=({\rm tr}(\Phi\Phi^\dagger))^2-\frac{1}{2}|{\rm tr}(\Phi\Phi)|^2$ which shows that the potential is generic.
In this section, we focus on the scalar sector and neglect the additional matter fields.
In Refs.~\cite{Sato:2018nqy,Chatterjee:2019rch}, the global $U(1)_{\rm PQ}$ symmetry is identified with the PQ symmetry once one introduces, e.g., $SU(2)$ doublet and $SU(3)_c$ vector-like fermion, i.e., the 
Kim--Shifman--Vainshtein--Zakharov (KSVZ)-like quarks~\cite{Kim:1979if,Shifman:1979if}
 and their coupling with $\Phi$. 
However, introducing such matter fields requires additional discussion because of subtleties associated with the $U(1)_{\rm PQ}-SU(2)-SU(2)$ anomaly and small instanton effects. We will discuss these subtleties at the end of this section.
The vacuum expectation value (VEV) of $\Phi$ is given by
\begin{align}
    \langle\Phi\rangle=
    \begin{pmatrix}
        v & 0\\
        0 & -v
    \end{pmatrix},~v>0.
\end{align}
The above form is general up to $SU(2)$ gauge transformations and the global $U(1)_{\rm PQ}$ transformation. This follows from the identity $\Phi^2=-\det(\Phi)\mathbf{1}_2$, together with $[\langle \Phi\rangle,\langle\Phi^\dagger\rangle]=0$.
The $SU(2)$ gauge symmetry is Higgsed down to $U(1)$ gauge symmetry.

To identify the possible string solutions, we study the first homotopy group
$\pi_1(\mathcal{M})$ of the vacuum manifold $\mathcal{M}$ together with explicit representatives of its non-trivial loops.
Conventionally, the vacuum manifold is written as the coset $G/H$, where $G$ denotes both the global and gauge symmetries of the theory and $H\subset G$ is the unbroken and unHiggsed
subgroup.
Note that the vacuum manifold is not identified 
by the gauge symmetry.
In the present model, however, the global and gauge symmetries are mixed, as is typical in the Lazarides--Shafi mechanism. 
Consequently, there are several natural choices for the symmetry group $G$, and different choices provide complementary perspectives on the topology of the vacuum manifold.

We first identify the global symmetry that acts faithfully
on the vacuum manifold in order to classify the strings.
The faithful symmetry on the vacuum manifold is defined by the condition
\begin{align}
\label{eq:faithful}
g,g'\in G_{\rm global},\quad g'\neq g
\quad\Rightarrow\quad
\exists\,\langle\mathcal{O}\rangle
\quad\text{such that}\quad
\langle R_{\mathcal{O}}(g)\mathcal{O}\rangle
\neq
\langle R_{\mathcal{O}}(g')\mathcal{O}\rangle,
\end{align}
where $G_{\rm global}$ denotes the global symmetry under consideration,
$\mathcal{O}$ is a gauge-invariant operator,
$R_{\mathcal{O}}(g)$ denotes the representation of $g$
acting on $\mathcal{O}$, and
$\langle\mathcal{O}\rangle$ is its vacuum expectation value.
The global symmetry acting faithfully on the vacuum manifold
is then $G_{\rm global, faithful} =  U(1)_{\rm PQ}/\mathbb{Z}_2$.

Here, we emphasize that we are concerned with the faithful
action on the vacuum manifold.
Alternatively, one may define the faithful global symmetry
by considering gauge-invariant operators without restricting
to their vacuum expectation values.
When only gauge-invariant operators constructed from
the scalar field without derivatives are considered,
the faithful symmetry remains $U(1)_{\rm PQ}/\mathbb{Z}_2$.
However, in general,
operators such as ${\rm tr}(\Phi D_\mu\Phi D_\nu\Phi)$ or
$\mathrm{tr}(\Phi F_{\mu\nu})$,
where $D_\mu$ is the covariant derivative and $F_{\mu\nu}$ is the $SU(2)$ field strength,
can distinguish the full $U(1)_{\rm PQ}$ transformations.
Thus, the PQ symmetry acting faithfully on the full set
of gauge-invariant operators is $U(1)_{\rm PQ}$.
Nevertheless, such operators do not acquire vacuum
expectation values in a Lorentz-invariant vacuum
and therefore do not affect the faithful action
on the vacuum manifold.

The quotient by $\mathbb{Z}_2$ arises because the vacuum expectation values of the $SU(2)$ gauge-invariant operators 
are invariant under 
$\Phi\rightarrow-\Phi$.
Taking
\begin{align}
G_{\rm global, faithful} =  U(1)_{\rm PQ}/\mathbb Z_2,\qquad
H_{\rm global}=\mathbb 1,
\end{align}
one finds
\begin{align}
\pi_1(U(1)/\mathbb Z_2)=\mathbb Z.
\end{align}
This implies the existence of a non-trivial winding corresponding to
\begin{align}
\arg\Phi
\in [0,\pi)
\end{align}
reflecting the $\mathbb Z_2$ identification.
If one ignored the $\mathbb Z_2$ quotient, the ordinary global string instead would have
$\arg\Phi \in [0,2\pi )$.
This viewpoint provides a simple way to identify the possible global strings through the faithful global symmetry.

However, the above homotopy argument alone does not determine an explicit representative of the non-trivial loop.
If one naively considers only the overall $U(1)$ phase rotation,
the asymptotic scalar configuration is
\begin{align}
\Phi(\theta)
=
e^{i\theta/2}
\begin{pmatrix}
v&0\\
0&-v
\end{pmatrix},
\end{align}
where $\theta\in[0,2\pi)$ denotes the azimuthal angle around the string.
This configuration does not return to the same configuration at $\theta=2\pi$,
and therefore does not define a closed loop in the vacuum manifold.
This indicates that the $SU(2)$ part must also participate in constructing the non-trivial loop.

To make this point more transparent,
we now adopt a different viewpoint and temporarily regard the gauge symmetry as a global symmetry or one may consider the limit where the gauge coupling is taken to zero.
In this viewpoint,
the Higgs field $\Phi$ itself serves as the ``gauge-invariant'' operator to identify the faithful symmetry.
Since $\Phi$ transforms in the adjoint representation,
the faithful symmetry associated with the gauge sector is
\begin{align}
SO(3)=SU(2)/\mathbb Z_2.
\end{align}
Unlike the previous construction,
the $U(1)_{\rm PQ}$ factor is now the ordinary $U(1)_{\rm PQ}$ without any quotient.
Although no $\mathbb Z_2$ quotient appears in the $U(1)_{\rm PQ}$ factor,
the same $\mathbb Z_2$ information is encoded in the disconnected component of the unbroken subgroup $H$, as discussed below.
Thus we take
\begin{align}
G=SO(3)\times U(1)_{\rm PQ}.
\end{align}
The unbroken subgroup is
\begin{align}
H=O(2)=U(1)\rtimes\mathbb Z_2,
\end{align}
where
 $U(1)$ is the unHiggsed subgroup $e^{i \gamma T_3 }\in SU(2)$
with $T_3 =  \fr{1}{2} \diag(1, -1)$, and
the disconnected $\mathbb Z_2$ component is generated by the combination
\begin{align}
e^{i\pi}\in U(1),
\qquad
e^{i\pi T_2} 
= i\sigma_2
\in SU(2)
\quad\text{with} \quad
T_2=
\frac12
\begin{pmatrix}
0&-i\\
i&0
\end{pmatrix}.
\end{align}
This combination means that 
the $\pi$ rotation $\vev{\Phi} \to e^{i\pi} \vev{\Phi}$ 
under the $U(1)_{\rm PQ}$ global symmetry 
is the gauge redundancy 
$\vev{\Phi} \to i\sigma_2 \vev{\Phi} (i\sigma_2)^\dagger $ 
with $i \sigma_2 \in SU(2)$.
We remark that this $\mathbb{Z}_2$ is not the center of $SU(2)$.

The vacuum manifold is therefore
\begin{align}
\mathcal M
\simeq
\frac{SO(3)\times U(1)}{O(2)} 
\simeq \frac{S^1 \times S^2}{{\mathbb Z}_2},
\end{align}
whose first homotopy group is again
\(
\pi_1(\mathcal M)\simeq \mathbb Z
\)~\cite{Chatterjee:2019rch}.

We can now construct an explicit representative of the non-trivial loop.
Far away from the string core,
the scalar field is written as
\begin{align}
\langle\Phi(\theta)\rangle
=
e^{i\beta(\theta)}
U(\theta)
\langle\Phi\rangle
U^\dagger(\theta),
\end{align}
where $\beta(\theta)$ denotes the global $U(1)_{\rm PQ}$ rotation and
$U(\theta)\in SU(2)$.

The ordinary global string is given by
\(
\beta(\theta)=\theta,
~
U(\theta)=\mathbf 1_2,
\)
whereas the Alice string corresponds to
\begin{align}
\beta(\theta)=\frac{\theta}{2},
\qquad
U(\theta)=
\exp\!\left(
i\frac{\theta}{2} T_2
\right).
\end{align}
The resulting scalar configuration becomes
\begin{align}
\langle\Phi(\theta)\rangle
=
ve^{i\theta/2}
\begin{pmatrix}
\cos(\theta/2)&-\sin(\theta/2)\\
-\sin(\theta/2)&-\cos(\theta/2)
\end{pmatrix},
\end{align}
which indeed defines a closed loop in the vacuum manifold.
Indeed, the endpoint satisfies
\begin{align}
(e^{i \beta(2\pi)}, U(2\pi))
= 
  (-1,  i\sigma_2) \in \mathbb{Z}_2 \subset
H=O(2),
\end{align}
so that the endpoint is identified with the starting point in the coset space $G/H$.
Therefore, the disconnected $\mathbb Z_2$ component of $H$ precisely plays the role of the $\mathbb Z_2$ quotient of the global symmetry 
$U(1)_{\rm PQ}/\mathbb{Z}_2$ encountered in the first viewpoint, leading to the Alice string solution. 
A numerical study of this Alice string was carried out in~\cite{Chatterjee:2019rch}.

The reason we refer to the above configuration as an Alice string becomes clear by examining how the generators of the unbroken subgroup \(H\) behave when one encircles the string. Far from the string core, the generators of the unHiggsed gauge symmetry are transported as
\begin{align}
    T^a(\theta)=U(\theta)\,T^a\,U^\dagger(\theta).
\end{align}
Here, the $H$ transformation generated by $T^a(\theta)$ preserves $\langle\Phi(\theta)\rangle$. 
The $U(1)_{\rm PQ}$ generator does not affect this transportation because it commutes with the $SU(2)$ generators.
If a generator is globally well-defined, it must satisfy
\begin{align}
    T^a(2\pi)=T^a.
\end{align}
However, for the unHiggsed \(U(1)\) generator
$
T^3=\frac12
\begin{pmatrix}
1 & 0\\
0 & -1
\end{pmatrix},
$
one finds
\begin{align}
\label{eq:T3flip}
    T^3(2\pi)=-T^3,
\end{align}
thus \(T^3\) is not globally well-defined around the string. In the present model this is not problematic, since the \(U(1)\subset SU(2)\) factor is gauged and may therefore be defined only locally, with appropriate patching between coordinate charts.
It should be noted that, even in the limit where the gauge coupling is taken to zero, this need not lead to an immediate inconsistency. One may still consider classical configurations without the gauge field and their small fluctuations, so string formation could in principle be studied in simulations.
What remains unclear, however, is whether the transformation generated by \(T^3\) with~\eqref{eq:T3flip} can be associated with a globally defined modulus or collective coordinate, which requires further analysis.
By contrast, the discrete unbroken element \(\exp(i\pi T_2)\) is globally well defined,
since
\begin{align}
    U(2\pi)\,\exp(i\pi T_2)\,U(2\pi)^\dagger=\exp(i\pi T_2).
\end{align}
Only the non-Abelian $SU(2)$ part matters here because the \(U(1)_{\rm PQ}\) generator is unchanged under the adjoint action, and hence there is no sense in which transport around the string makes it globally ill-defined.
This charge-flipping behavior under transport around the string is why the configuration is called an Alice string, following the terminology of \cite{Schwarz:1982ec}.

An Alice-string configuration with the same PQ winding
but opposite gauge flux is obtained by replacing
$U(\theta)$ with $U(\theta)^{-1}$.
The two configurations therefore carry a total PQ winding
equal to that of an ordinary global string, while their
asymptotic gauge fluxes cancel.
This suggests a possible splitting channel of a global
string into two Alice strings with opposite gauge fluxes,
as discussed in~\cite{Chatterjee:2019rch}.
We examine analogous splitting channels in the $SU(3)$
and $SU(4)$ models below.

Now we introduce the matter fields, namely KSVZ-like quarks \(Q\) and \(\bar Q\), which are Weyl fermions transforming in the fundamental and anti-fundamental representations of \(SU(2)\) and \(SU(3)_c\), respectively. Their \(U(1)_{\rm PQ}\), \(SU(2)\), and \(SU(3)_c\) quantum numbers are denoted by
\begin{align}
Q:(-1,\Box,\Box),\qquad \bar Q:(0,\bar\Box,\bar\Box).
\end{align}
The scalar \(\Phi\) couples to the KSVZ quarks as
\begin{align}
\mathcal{L}\supset y\Phi Q\bar Q+\text{h.c.}
\end{align}
The \(U(1)_{\rm PQ}\) symmetry is then anomalous, with
\begin{align}
\mathcal{A}(U(1)_{\rm PQ}-SU(2)^2)=-3,~\mathcal{A}(U(1)_{\rm PQ}-SU(3)_c^2)=-2.
\end{align}
Since the two anomaly coefficients are coprime, no nontrivial
anomaly-free discrete subgroup of $U(1)_{\rm PQ}$ remains.
The mixed $U(1)_{\rm PQ}$--$SU(2)^2$ anomaly may induce an
additional axion potential through constrained instanton
effects~\cite{Affleck:1980mp} or via the Witten effect in the
presence of a finite density of monopoles%
~\cite{Witten:1979ey,Fischler:1983sc,Kawasaki:2015lpf,Sato:2018nqy}.

At first sight, the odd coefficient of the $SU(2)$ anomaly
may appear to be in tension with the $\mathbb{Z}_2$
identification discussed above.
However, the scalar backgrounds $\langle\Phi\rangle$ and
$-\langle\Phi\rangle$ are related by an $SU(2)$ gauge
transformation. Any gauge-invariant effective potential
must therefore assign them the same energy, irrespective
of the PQ anomalies.
This observation provides a nontrivial consistency
condition for explicit calculations of the axion
potential induced by instantons and the Witten effect.

We also note that the mixed $U(1)_{\rm PQ}$--$SU(2)^2$ anomaly
can be canceled by introducing additional $SU(2)$-charged
matter fields coupled to $\Phi$ (see the $SU(N)$ model in
the next section for an example).

As shown above, the Alice string carries both a global PQ winding
and an $SU(2)$ gauge flux, without relying on an identification
through the center of $SU(2)$. The model also admits magnetic
monopoles associated with
$\pi_2(SU(2)/U(1))=\mathbb{Z}$.
One may therefore ask whether a string can break through
monopole--antimonopole pair creation.

In the scalar sector considered here, such a decay is obstructed
by the nonzero winding of the gauge-invariant quantity $\det\Phi$.
For a closed contour $C$ linking the string, this winding is
\begin{align}
    \nu(C)=\frac{1}{2\pi}\oint_C d\arg\det\Phi,
\end{align}
with $\nu=1$ for a minimal Alice string.
If the string terminated on an isolated monopole, a contour
linking the string could be contracted to a point without
crossing either the string core or the monopole core, contradicting $\nu\neq 0$.
Thus, an ordinary monopole cannot provide an endpoint for
a string carrying this global winding.
This is consistent with the general obstruction to the breaking
of global strings discussed in Ref.~\cite{Polchinski:2005bg}.

A related consistency requirement arises if an axion potential
is introduced and domain walls become attached to the strings.
The proposed string-breaking process would then also require
a corresponding rearrangement of the attached walls.
It is not clear how monopole--antimonopole pair creation
localized near the string core alone could produce a consistent
string--wall configuration of this kind.

These considerations suggest that monopole-induced string
breaking is not the process underlying the realization of
the Lazarides--Shafi mechanism considered here.
As we discuss below, Alice and center strings and their possible
splitting channels play a central role in our analysis of
this mechanism.
In particular, splitting a higher-winding string into
lower-winding strings can reduce the number of domain walls
attached to each string while preserving the total global winding.

\section{The general $SU(N)$ model}
\label{sec:SUN}

We consider the $SU(N)$ gauge model proposed in~\cite{Ardu:2020qmo,Yin:2020dfn}\cite{Lu:2023ayc}.%
\footnote{
The model was originally introduced to address the axion quality problem~\cite{Georgi:1981pu,Kamionkowski:1992mf,Holman:1992us,Barr:1992qq,Ghigna:1992iv,Dine:1992vx,Kallosh:1995hi} for $N\gg 1$. However, for simplicity, we focus on relatively small values of $N$ in this paper, for which the quality problem may not be fully resolved.
}
 In this section we formulate the model and its vacuum structure for general $N$. The explicit $N=3$ and $N=4$ string configurations will be discussed separately in Secs.~\ref{sec:SU3} and~\ref{sec:SU4}.

\subsection{The $SU(N)$ model}

We introduce a complex scalar field $S$ transforming in the two-index symmetric representation of $SU(N)$,
\begin{align}
    S \to U S U^T,
\end{align}
where $U$ is an element of $SU(N)$.
The scalar potential is given by
\begin{align}
\label{eq:potential}
    V
    =
-    m^2 {\rm tr}(SS^\dagger)
    +\lambda \left[{\rm tr}(SS^\dagger)\right]^2
    +\lambda' {\rm tr}(SS^\dagger SS^\dagger),
\end{align}
where $m$ is a mass parameter, and $\lambda$ and $\lambda'$ are real dimensionless couplings.
For simplicity, we neglect the coupling between $S$ and the Standard Model Higgs field $H$.
The potential is invariant under the global $U(1)$ symmetry,
\begin{align}
    S \to S e^{i\alpha},
\end{align}
which is identified as the PQ symmetry after introducing the extra quarks discussed below.
Note that this scalar sector also encompasses the
$SU(2)$ model with an adjoint Higgs field discussed in
the previous section, since the adjoint representation
of $SU(2)$ is equivalent to the two-index symmetric
representation via the invariant epsilon tensor.
The discussion of the vacuum manifold below therefore
also applies to the $SU(2)$ model.

We assume that the scalar field acquires the vacuum expectation value,
\begin{align}
    \langle S\rangle
    =v\mathbb{1}_N,
    \qquad
    v=\sqrt{\frac{m^2}{2\lambda N+2\lambda'}},
\end{align}
which is realized in the parameter region
\begin{align}
    m^2>0,\qquad
    N\lambda+\lambda'>0,\qquad
    \lambda'>0,
\end{align}
as can be seen from the analysis of the potential in~\eqref{eq:potential}.
The condition $m^2>0$ is required for the scalar field to develop a nonzero vacuum expectation value.
The condition $N\lambda+\lambda'>0$ ensures that the potential is bounded from below, while the conditions $N\lambda+\lambda'>0$ and $\lambda'>0$ guarantee that the vacuum is a local minimum.
The form of the vacuum expectation value proportional to the identity matrix follows from the stationary conditions of the potential.
The Takagi decomposition ensures that a complex symmetric matrix can be diagonalized by a unitary transformation, allowing the vacuum expectation value to be brought into a diagonal form with non-negative entries.
The vacuum expectation value higgses the gauge symmetry as
\begin{align}
    SU(N)\to SO(N).
\end{align}

To identify the global $U(1)$ symmetry with the PQ symmetry, we introduce KSVZ quarks $Q$ and $\tilde Q$ transforming as $(3,N)$ and $(\bar 3,N)$ under $SU(3)_c\times SU(N)$, respectively. They couple to $S$ through
\begin{align}
    \mathcal{L}\supset y_Q S^\dagger Q\tilde Q+\text{h.c.}
\end{align}
Once $S$ acquires a vacuum expectation value, $Q$ and $\tilde Q$ become massive. Taking the PQ charge of $S$ to be positive, either $Q$ or $\tilde Q$ must carry a positive PQ charge. Consequently, the KSVZ quarks generate nonvanishing anomaly coefficients for $U(1)_{\rm PQ}\text{-}SU(3)_c^2$, $U(1)_{\rm PQ}\text{-}SU(N)^2$, and $SU(N)^3$.

In addition to $SU(N)^3$ anomaly, 
the $U(1)_{\rm PQ}\text{-}SU(N)^2$ anomaly is problematic because it induces an axion coupling to the topological term of the unHiggsed $SO(N)\subset SU(N)$ gauge group. The resulting nonperturbative dynamics can generate an additional contribution to the axion potential and shift its minimum away from the CP-conserving point, thereby spoiling the axion solution to the strong CP problem.

To eliminate these additional anomalies, we introduce three flavors of fermions $L_i$ and $\tilde L_i$ $(i=1-3)$, transforming as $(1,\bar N)$ and $(1,\bar N)$, respectively, with the coupling
\begin{align}
    \mathcal{L}\supset y_L S L_i\tilde L_i+\text{h.c.}
\end{align}
Their PQ charges are opposite to those of the KSVZ sector, such that their contribution cancels the $U(1)_{\rm PQ}\text{-}SU(N)^2$ anomaly while leaving the QCD anomaly nonvanishing.

The PQ symmetry has a mixed anomaly with the QCD gauge symmetry.
With the PQ charge of $S$ normalized to unity, the anomaly
coefficient is given by
\begin{align}
    \mathcal{A}(U(1)_{\rm PQ}\text{-}SU(3)_c^2)
    =N(q_Q+q_{\tilde Q})=N,
\end{align}
where $q_Q$ and $q_{\tilde Q}$ denote the PQ charges of
$Q$ and $\tilde Q$, respectively, satisfying
$q_Q+q_{\tilde Q}=1$.

This anomaly gives rise to the axion coupling to the QCD
topological term,
\begin{align}
    \mathcal{S}_{\rm top}
    =\frac{N}{8\pi^2}
    \int \theta_a\,{\rm tr}(G\wedge G),
\end{align}
where $G$ denotes the $SU(3)_c$ field strength and
$\theta_a$ is the overall phase of $S$, parametrized as
\begin{align}
    S=v e^{i\theta_a}\mathbb{1}_N
\end{align}
along the PQ direction of the vacuum manifold.

The nonperturbative QCD dynamics generate an axion potential
of the form
\begin{align}
    V_a(\theta_a)=V_{\rm QCD}(N\theta_a),
\end{align}
where $V_{\rm QCD}$ is a $2\pi$-periodic function.
Here, the QCD vacuum angle has been absorbed into
$\theta_a$.
Consequently, as the overall phase $\theta_a$ varies
from $0$ to $2\pi$, 
$N\theta_a$ varies from $0$ to $2\pi N$.
The axion potential thus exhibits $N$ degenerate minima,
located at
\begin{align}
    \theta_a^{(k)}=\frac{2\pi k}{N},
    \qquad k=0,1,\ldots,N-1.\label{eq:ZNvacua}
\end{align}
This would imply a domain wall number of $N$.
However, as we will discuss below, these vacua are
related to one another by $SU(N)$ gauge transformations.

\subsection{Vacuum structure and minimal winding}
\label{subsec:general-vacuum}

We first identify the faithful PQ symmetry in the scalar sector and then determine the vacuum manifold by formally treating the gauge and global transformations on the same footing. Let the PQ transformation act as
\begin{align}
    S\to e^{i\beta}S,
    \qquad \beta\in[0,2\pi).
\end{align}
Since $\det U=1$ for $U\in SU(N)$, the operator $\det S$ is gauge invariant and transforms as
\begin{align}
   \langle \det S\rangle \to e^{iN\beta}\langle\det S\rangle.
\end{align}
Thus, the faithful PQ symmetry on the vacuum manifold is
\begin{align}
    U(1)_{\rm PQ}/\mathbb{Z}_N,
\end{align}
and the phase $\beta'=N\beta$ has period $2\pi$ and acts on $\det S$ with unit charge. Consequently,
\begin{align}
    \pi_1\!\left(U(1)_{\rm PQ}/\mathbb{Z}_N\right)=\mathbb{Z},
\end{align}
and the minimal PQ winding corresponds to a $2\pi$ change of $\arg\det S$, or equivalently to a $2\pi/N$ change of the overall phase of $S$.

To exhibit the full vacuum manifold, it is convenient to use the charge-two convention for the global $U(1)_{\rm PQ}$,%
\footnote{The same convention can be adopted
in the $SU(2)$ model discussed in the previous section,
leading to the same vacuum manifold as obtained below
for $N=2$.}
\begin{align}
    S\to e^{2i\alpha}USU^T,
    \qquad U\in SU(N),
    \qquad \alpha\in[0,2\pi).
    \label{eq:SUN-U1}
\end{align}
Defining $V=e^{i\alpha}U$, this becomes
\begin{align}
    S\to VSV^T,
    \qquad V\in U(N).
\end{align}
The decomposition of $V$ into $U$ and $e^{i\alpha}$ has a $\mathbb{Z}_N$ redundancy,
\begin{align}
    [SU(N)\times U(1)]/\mathbb{Z}_N\simeq U(N).
\end{align}
The action on $S$ is still not faithful, because $V$ and $-V$ induce the same transformation. Therefore the faithful group acting on the scalar sector is
\begin{align}
    G=U(N)/\mathbb{Z}_2.
    \label{eq:general-G}
\end{align}
This expression is valid for both odd and even $N$, although the embedding of the $\mathbb{Z}_2$ kernel is different. For even $N$, 
a center element $-\mathbb{1}_N\in SU(N)$  already acts trivially on $S$ without using the global $U(1)$. For odd $N$, $-\mathbb{1}_N\notin SU(N)$, but the same $\mathbb{Z}_2$ kernel is present in the combined $U(N)$ description of Eq.~\eqref{eq:SUN-U1}.

For the vacuum $\langle S\rangle=v\mathbb{1}_N$, an unbroken transformation satisfies
\begin{align}
    V\langle S\rangle V^T=\langle S\rangle,
\end{align}
or equivalently $VV^T=\mathbb{1}_N$. Together with unitarity, this implies $V\in O(N)$. Including the same $\mathbb{Z}_2$ identification, the faithful unbroken group is
\begin{align}
    H=O(N)/\mathbb{Z}_2.
    \label{eq:general-H}
\end{align}
The common quotient cancels in the coset, and the vacuum manifold is therefore
\begin{align}
    \mathcal{M}_N \simeq G/H = U(N)/O(N),
    \qquad
    \pi_1(\mathcal{M}_N) \simeq \mathbb{Z}.
    \label{eq:general-vacuum-manifold}
\end{align}
Here we used the standard result for the first homotopy group of $U(N)/O(N)$~\cite{Arnold:1967}.

A particularly simple representative of the generator of $\pi_1(\mathcal{M}_N)$ is
\begin{align}
    S_{\rm A}(\theta)
    =v\,\operatorname{diag}(1,\ldots,1,e^{i\theta}),
    \qquad 0\leq\theta\leq2\pi.
    \label{eq:general-Alice-S}
\end{align}
Indeed,
\begin{align}
    \det S_{\rm A}(\theta)=v^N e^{i\theta},
\end{align}
so that $\det S$ winds once and the PQ winding is $1/N$. In the $U(N)$ description this loop can be written as
\begin{align}
    S_{\rm A}(\theta)
    =V_{\rm A}(\theta)\langle S\rangle V_{\rm A}^T(\theta),
    \qquad
    V_{\rm A}(\theta)=\operatorname{diag}(1,\ldots,1,e^{i\theta/2}).
\end{align}
At the end of the circuit, we have a reflection matrix,
\begin{align}
    V_{\rm A}(2\pi)=r_N \equiv\operatorname{diag}(1,\ldots,1,-1)\in O(N),
\end{align}
so the path is closed in $U(N)/O(N)$ although it is not closed in $U(N)$. Decomposing $V_{\rm A}=e^{i\alpha}U_{\rm A}$ with $U_{\rm A}\in SU(N)$ gives
\begin{align}
    U_{\rm A}(2\pi)=e^{-i\pi/N}r_N,
    \qquad
    U_{\rm A}(2\pi)^2=e^{-2\pi i/N}\mathbb{1}_N.
    \label{eq:general-Alice-root}
\end{align}
Since $U_{\rm A}(2\pi)U_{\rm A}(2\pi)^T=e^{-2\pi i/N}\mathbf{1}_N$,
this $SU(N)$ transformation relates neighboring minima in
Eq.~(\ref{eq:ZNvacua}) for both odd and even $N$.
Thus the minimal loop closes through a noncentral element whose square lies in the $SU(N)$ center. Its conjugation flips the generators mixing the last direction with the first $N-1$ directions, which is the Alice property. We therefore refer to Eq.~\eqref{eq:general-Alice-S} as the minimal Alice-string representative.

For comparison, a center endpoint $z^k=e^{2\pi i k/N}\mathbb{1}_N\in SU(N)$ acts on $S$ through its square, $S\to z^{2 k} S$. Hence the center can realize the minimal PQ winding $1/N$ when $N$ is odd, because multiplication by $2$ is invertible modulo $N$. For even $N$, the center accesses only even units of the determinant winding, and the smallest positive center-string winding is instead $2/N$. This odd--even distinction will be illustrated explicitly for $N=3$ and $N=4$ in the following sections.

Unless otherwise stated, in the remainder of the paper we restrict the discussion of the string solutions to the scalar sector.

\section{String configurations in the $SU(3)$ model}
\label{sec:SU3}
In this section, we show string configurations which 
correspond to the global, center, and Alice strings.
After classifying these three strings by the asymptotic configurations, 
we discuss the configurations of the strings in the whole space.

\subsection{Representative loops in the vacuum manifold}

For $N=3$, the general results of Sec.~\ref{sec:SUN} give
\begin{align}
    \mathcal{M}_3\simeq U(3)/O(3),
    \qquad
    \pi_1(\mathcal{M}_3)=\mathbb{Z},\label{eq:U(3)/O(3)}
\end{align}
and the minimal PQ winding is $1/3$. The vacuum manifold $U(3)/O(3)$ also appears in the study of non-Abelian Alice strings in two-flavor dense QCD~\cite{Fujimoto:2020dsa,Fujimoto:2021bes,Fujimoto:2021wsr}.\footnote{
The vacuum manifold in Eq.~(\ref{eq:U(3)/O(3)}) is equivalent to the
$\langle dd\rangle$ order-parameter manifold of Refs.~\cite{Fujimoto:2020dsa,Fujimoto:2021bes,Fujimoto:2021wsr},
\begin{equation}
    \frac{SU(3)_C \times U(1)_B}
         {SO(3)_C \rtimes (\mathbb{Z}_6)_{C+B}}
    \simeq \frac{U(3)}{O(3)} \nonumber.
\end{equation}
Indeed, under the surjective homomorphism
$p(g,e^{i\theta_B})=e^{i\theta_B}g$, the stabilizer of the
symmetric condensate is precisely $p^{-1}(O(3))$, since
$e^{2i\theta_B}gg^T=\mathbf{1}_3$ if and only if
$p(g,e^{i\theta_B})\in O(3)$.
}
For odd $N$, a center endpoint can realize the same minimal determinant winding as the Alice representative, so in the $SU(3)$ model both center and Alice strings occur in the minimal-winding sector.

Far from the string core, we write
\begin{align}
    S(\theta)
    =e^{i\beta(\theta)}
    U(\theta)\langle S\rangle U(\theta)^T,
    \qquad U(\theta)\in SU(3),
\end{align}
where $\theta$ denotes the azimuthal angle around the string. In this notation, $\beta=2\alpha$ in Eq.~\eqref{eq:SUN-U1}.
We have three types of the strings depending on 
the asymptotic configurations.
\begin{itemize}
 \item The axion string.
The configuration is given by $\beta(\theta)=\theta$ and $U(\theta)=\mathbb{1}_3$, yielding
\begin{align}
    S_{\rm global}(\theta)=ve^{i\theta}\mathbb{1}_3.
\end{align}
\item The center string. 
A loop that closes through an $SU(3)$ center can instead be constructed as
\begin{align}
    \beta(\theta)=\frac{\theta}{3},
    \qquad
    U(\theta)=\exp\left(\frac{i\theta}{3}T_8\right)
 = \diag (e^{\fr{i \theta }{3}}, e^{\fr{i \theta }{3}} ,e^{- \fr{2 i \theta }{3}}),
    \qquad
    T_8=\operatorname{diag}(1,1,-2).
\end{align}
This gives
\begin{align}
    S_{\rm center}(\theta)
    =v\operatorname{diag}(e^{i\theta},e^{i\theta},e^{-i\theta}).
\end{align}
At $\theta=2\pi$, $U(2\pi)=e^{2\pi i/3}\mathbb{1}_3$ is a center element. Thus, in this configuration, the center identification is used to close the loop $e^{i\beta (2\pi)} U(2\pi)^2 = \mathbb{1}_3$.
The use of such a center identification to address the domain wall problem was originally proposed by Lazarides and Shafi~\cite{Lazarides:1982tw}. We refer to this configuration as the center string.
\item The Alice string.
There is another type of minimal-winding configuration, obtained by taking
\begin{align}
    \beta(\theta)=\frac{\theta}{3},
    \qquad
    U(\theta)=\exp\left(-\frac{i\theta}{6}T_8\right)
 = 
\diag (e^{-\fr{i\theta}{6}}, e^{-\fr{i\theta}{6}}, e^{\fr{i\theta}{3}}).
\end{align}
The scalar configuration is then
\begin{align}
    S_{\rm Alice}(\theta)
    =v\operatorname{diag}(1,1,e^{i\theta}),
\end{align}
whose determinant winds once. Although $U(2\pi)$ is not an $SU(3)$ center element, the corresponding $U(3)$ representative ends at
\begin{align}
    V(2\pi)
 = e^{\fr{2\pi i }{6}} \cdot 
\diag (e^{-\fr{2\pi i}{6}}, e^{-\fr{2\pi i}{6}}, e^{\fr{2\pi i}{3}})
= r_3 = \operatorname{diag}(1,1,-1)\in O(3).
\end{align}
Consequently, the path closes in $U(3)/O(3)$ even though it does not close in $U(3)$. 
Moreover, the holonomy acts nontrivially on the generators of the unHiggsed $SO(3)$. In particular, choosing the generators as 
$T^a=(\lambda_2,\lambda_5,\lambda_7)$ of the Gell-Mann matrices, 
one finds
\begin{align}
U(2\pi)T^aU(2\pi)^\dagger
=(T^1,-T^2,-T^3),
\end{align}
demonstrating the Alice nature of the string. This configuration therefore represents the minimal-winding Alice string.

\end{itemize}

\subsection{Configurations of Alice and center strings}
For $SU(3)$, Alice strings were found in Refs.~\cite{Fujimoto:2020dsa,Fujimoto:2021bes,Fujimoto:2021wsr}.
To describe Alice and center strings, we consider the following cylindrically symmetric ansatz:
\begin{align}
S&=v\,\mathrm{diag}
\left(f_1(r)e^{in_1\theta},
f_1(r)e^{in_1\theta},
f_2(r)e^{in_2\theta}\right),\\
A_r&=0,\qquad
A_\theta=\frac{1-g_1(r)}{6}
\mathrm{diag}(1,1,-2),
\end{align}
where $n_1,n_2\in\mathbb Z$, and $f_1(r)$, $f_2(r)$, and $g_1(r)$ are radial profile functions. Here, $A_r$ and $A_\theta$ denote the coordinate components of the gauge connection in polar coordinates, $A=A_r\,dr+A_\theta\,d\theta$.

We define the global winding number as
\begin{align}
\omega=\frac{2n_1+n_2}{3},
\end{align}
which measures the winding of $\frac{1}{3}\arg\det S$ around the string.

In the following, we discuss the center and Alice string configurations within this ansatz. The equations of motion for the radial profile functions and their boundary conditions are given in Appendix~\ref{app:profile}.

\subsubsection{Center string}

The minimal-winding center string corresponds to
$(n_1,n_2)=(1,-1)$ and has $\omega=1/3$. Its asymptotic configuration is
\begin{align}
S_{\rm C}
&\sim v\,\mathrm{diag}(e^{i\theta},e^{i\theta},e^{-i\theta})
\nonumber\\
&=ve^{i\theta/3}U_{\rm C}(\theta)U_{\rm C}^T(\theta),\\
U_{\rm C}(\theta)
&=\exp\left[
\frac{i\theta}{3}\mathrm{diag}(1,1,-2)
\right],\\
A_{\theta,{\rm C}}
&\longrightarrow\frac13\mathrm{diag}(1,1,-2).
\end{align}
At $\theta=2\pi$,
\begin{align}
U_{\rm C}(2\pi)=e^{2\pi i/3}\mathbb1_3.
\end{align}
The gauge path therefore ends at a center element of $SU(3)$. Its action on the symmetric-tensor scalar cancels the accumulated PQ phase, making $S_{\rm C}$ single-valued.

\subsubsection{Alice string}

The minimal-winding Alice string corresponds to
$(n_1,n_2)=(0,1)$ and also has $\omega=1/3$. Its asymptotic configuration is
\begin{align}
S_{\rm A}
&\sim v\,\mathrm{diag}(1,1,e^{i\theta})
\nonumber\\
&=ve^{i\theta/3}U_{\rm A}(\theta)U_{\rm A}^T(\theta),\\
U_{\rm A}(\theta)
&=\exp\left[
-\frac{i\theta}{6}\mathrm{diag}(1,1,-2)
\right],\\
A_{\theta,{\rm A}}
&\longrightarrow-\frac16\mathrm{diag}(1,1,-2).
\end{align}
The endpoint of the gauge path is
\begin{align}
U_{\rm A}(2\pi)
=e^{-i\pi/3}\mathrm{diag}(1,1,-1),
\qquad
U_{\rm A}(2\pi)^2=e^{-2\pi i/3}\mathbb1_3.
\end{align}
Thus, the path closes through a square root of a center element. Conjugation by this endpoint reverses the signs of the unHiggsed $SO(3)$ generators mixing the third component with the first or second component. This is the Alice property of the string.

Unlike the center string, the Alice string has two unwound scalar components. Its core boundary conditions are therefore
\begin{align}
f_1'(0)=0,\qquad f_2(0)=0.
\end{align}
In particular, $f_1$ need not vanish at the core.

\subsection{String tensions and possible splitting channels}

Both the center and Alice strings carry the minimal PQ winding $\omega=1/3$, corresponding to a unit winding of the QCD axion phase. To explore possible decay channels of the string--wall network, we also consider strings with larger winding.

An illustrative channel is the splitting of an ordinary global string with $\omega=1$ into one center string and two Alice strings. For the asymptotic configurations written above,
\begin{align}
S_{\rm G}
&=\frac{1}{v^2}S_{\rm A}S_{\rm A}S_{\rm C},\\
0&=A_{\theta,{\rm C}}+2A_{\theta,{\rm A}}.
\end{align}
These relations show that the proposed daughter strings reproduce both the scalar winding and the vanishing gauge flux of the parent global string.
The gauge flux can be characterized by the holonomy
$\mathcal{P}\exp(i\oint  A_\theta\,d\theta)$, which generalizes the
Aharonov--Bohm phase factor in a $U(1)$ gauge theory.
A trivial holonomy,
$\mathcal{P}\exp(i\oint A_\theta\,d\theta)=\mathbb{1}$,
corresponds to a trivial Aharonov--Bohm phase factor, including
the case of vanishing gauge flux.
The holonomy transforms under gauge transformations,
and its eigenvalues are gauge invariant.
When analyzing possible splitting channels, it is often useful to
retain the full holonomy matrices, since their relative orientations
in the gauge group are not captured by the eigenvalues of each
holonomy separately.

To investigate whether a string can split into several
strings with smaller windings, we compare the tension
of the parent string with the total energy per unit length
of the daughter-string configuration.

The tension of an isolated string with winding $\omega$
takes the form
\begin{align}
    T(\omega;R_{\rm IR})
    =6\pi v^2\omega^2\log(m R_{\rm IR})+T_{\rm finite},
\end{align}
where $R_{\rm IR}$ is the infrared cutoff and $T_{\rm finite}$
denotes the finite contribution, including the string-core
energy.
For sufficiently large $R_{\rm IR}$, the logarithmic contribution
dominates the tension.
The radial profile equations and boundary conditions
are presented in Appendix~\ref{app:profile}.

When a string splits into several daughter strings,
the total energy per unit length is not simply given by
the sum of their individual tensions.
Even when the daughter strings are well separated,
their field configurations overlap,
giving rise to an interaction energy.
We therefore write the total energy per unit length
of the daughter-string configuration as
\begin{align}
    T_{\rm split}=\sum_X T_X+T_I,
\end{align}
where $T_X$ denotes the tension of the individual string
located at $X$, and $T_I$ denotes the interaction energy
per unit length among the strings.

As derived in Appendix~\ref{app:interaction},
the interaction energy in the well-separated limit
is approximately given by
\begin{align}
    T_I
    &\approx
    6v^2\sum_{X<Y}\omega_X\omega_Y I_{XY},\\
    I_{XY}
    &\approx 2\pi\log\frac{R_{\rm IR}}{r_{XY}},
\end{align}
where $\omega_X$ denotes the PQ winding of the string
located at $X$, $r_{XY}$ is the separation between
the strings at $X$ and $Y$, and $R_{\rm IR}$ is the common
infrared cutoff, which may be taken to be the Hubble
radius $H^{-1}$ in the cosmological context.

Using the conservation of the total PQ winding,
\begin{align}
    \omega=\sum_X\omega_X,
\end{align}
we obtain the difference between the energy per unit
length of the daughter-string configuration and the
tension of the parent string,
\begin{align}
    \Delta T
    &\equiv T_{\rm split}-T_{\rm parent}
    \nonumber\\
    &\approx
    -12\pi v^2\sum_{X<Y}
    \omega_X\omega_Y\log(mr_{XY})
    +\Delta T_{\rm finite},
\end{align}
where $\Delta T_{\rm finite}$ denotes the difference
between the finite contributions to the tensions of
the daughter strings and the parent string.
Note that the dependence on the infrared cutoff $R_{\rm IR}$
cancels in the energy difference.

For $\omega_X\omega_Y>0$, the energy decreases with
increasing separation, indicating a repulsive interaction
between the daughter strings.
Therefore, for sufficiently large separations,
the configuration of separated strings is energetically
favored over the original higher-winding string,
provided that the logarithmic contribution dominates
over the finite contributions.

In particular, this argument applies to the splitting
of an ordinary global string into two Alice strings
and one center string, all of which carry the same
PQ winding $\omega_X=1/3$.

It should be emphasized, however, that the above analysis
is valid only in the well-separated regime.
At shorter distances, interactions mediated by the gauge
and massive scalar fields, as well as the deformation
and overlap of the string cores, can become important.
Thus, although the separated configuration is energetically
favored at sufficiently large distances, this does not
necessarily imply that the parent string is unstable
against splitting.
A potential energy barrier may prevent the splitting
from occurring.
A numerical analysis of the full field configurations
is needed to determine whether the parent string
actually undergoes such a splitting.

\section{String configurations in the $SU(4)$ model}
\label{sec:SU4}

In the $SU(3)$ case, both the center string and the Alice string
can realize the minimal winding. In the $SU(4)$ case, only the
Alice string realizes the minimal winding, while the center string
carries twice the winding of the Alice string.
This difference follows from the general odd--even distinction
discussed in Sec.~\ref{subsec:general-vacuum}: the two-index
symmetric Higgs field transforms trivially under the $\mathbb{Z}_2$
subgroup of the $SU(4)$ center, so the center alone cannot realize
a unit winding of $\det S$.

\subsection{Alice and center strings}

For $N=4$, the vacuum manifold is
\begin{align}
    \mathcal{M}_4\simeq U(4)/O(4),
    \qquad
    \pi_1(\mathcal{M}_4)=\mathbb{Z},
\end{align}
and the minimal PQ winding is $1/4$.

We consider the diagonal ansatz
\begin{align}
S&=v\,\mathrm{diag}
\left(f_1(r)e^{in_1\theta},
f_2(r)e^{in_2\theta},
f_3(r)e^{in_3\theta},
f_4(r)e^{in_4\theta}\right),\\
A_r&=0,\qquad
A_\theta=\mathrm{diag}(a_1(r),a_2(r),a_3(r),a_4(r)),
\qquad
\sum_{i=1}^4a_i(r)=0,
\end{align}
where $n_i\in\mathbb Z$.
The global winding number and the asymptotic string tension
are given by
\begin{align}
\omega&=\frac14\sum_{i=1}^4n_i,\\
T(R)&=8\pi v^2\omega^2\log(mR)+T_{\rm finite}.
\end{align}
The corresponding radial profile equations are given in
Appendix~\ref{app:profile}.

Far from the string core, the scalar and gauge fields can be
written as
\begin{align}
    S(\theta)&\sim ve^{i\omega\theta}U(\theta)U(\theta)^T,\\
    U(\theta)&=\exp(i\theta H),\\
    A_\theta&\longrightarrow H,
\end{align}
where
\begin{align}
    H=\frac12\mathrm{diag}
    (n_1-\omega,n_2-\omega,n_3-\omega,n_4-\omega).
\end{align}
In particular, $\arg\det S$ winds by $2\pi\sum_i n_i$
around the string.

\subsubsection{Center string}

A representative center string is specified by
$(n_1,n_2,n_3,n_4)=(1,1,1,-1)$, giving $\omega=1/2$.
Its asymptotic configuration is
\begin{align}
    S_{\rm C}
    &\sim v\,\mathrm{diag}
    (e^{i\theta},e^{i\theta},e^{i\theta},e^{-i\theta}),\\
    U_{\rm C}(\theta)
    &=\exp\left(\frac{i\theta}{4}T_{15}\right),\\
    A_{\theta,{\rm C}}
    &\longrightarrow\frac14 T_{15},
\end{align}
where
\begin{align}
    T_{15}=\mathrm{diag}(1,1,1,-3).
\end{align}
The gauge path ends at
\begin{align}
    U_{\rm C}(2\pi)=i\mathbb1_4,
\end{align}
whose action on $S$ cancels the PQ phase accumulated around
the string.

Since
\begin{align}
    \det S_{\rm C}(\theta)\sim v^4e^{2i\theta},
\end{align}
the center string carries twice the minimal winding.

For this representative, the profile equations admit the
reduced ansatz
\begin{align}
    f_1=f_2=f_3,
    \qquad
    A_\theta=h(r)T_{15}.
\end{align}
Thus, two scalar profiles and one gauge profile suffice to
compute its radial solution.

\subsubsection{Alice strings}

A minimal-winding Alice string is specified by
$(n_1,n_2,n_3,n_4)=(0,0,0,1)$, giving $\omega=1/4$.
Its asymptotic configuration is
\begin{align}
    S_{\rm A}
    &\sim v\,\mathrm{diag}(1,1,1,e^{i\theta}),\\
    U_{\rm A}(\theta)
    &=\exp\left(-\frac{i\theta}{8}T_{15}\right),\\
    A_{\theta,{\rm A}}
    &\longrightarrow-\frac18 T_{15}.
\end{align}
In this case, $\det S_{\rm A}(\theta)\sim v^4e^{i\theta}$,
and hence the determinant winds only once.

The gauge path ends at
\begin{align}
    U_{\rm A}(2\pi)
    =e^{-i\pi/4}\mathrm{diag}(1,1,1,-1),
    \qquad
    U_{\rm A}(2\pi)^2=-i\mathbb1_4.
\end{align}
The corresponding $U(4)$ representative,
$V_{\rm A}(\theta)=e^{i\theta/8}U_{\rm A}(\theta)$,
satisfies
\begin{align}
    V_{\rm A}(2\pi)
    =\mathrm{diag}(1,1,1,-1)\in O(4),
\end{align}
so the path closes in $U(4)/O(4)$.

Conjugation by $U_{\rm A}(2\pi)$ reverses the signs of
the unHiggsed $SO(4)$ generators $J_{a4}$, with $a=1,2,3$,
while leaving $J_{ab}$ unchanged.
This is the Alice property of the string.

The same reduced profile ansatz can be used as for the
center string.
The core boundary conditions are different, however:
the three unwound scalar components obey $f_1'(0)=0$,
whereas the wound component obeys $f_4(0)=0$.

For the discussion of string splitting below, it is also
useful to consider another minimal-winding configuration
specified by $(n_1,n_2,n_3,n_4)=(1,1,1,-2)$:
\begin{align}
    S_{\rm A}^{(2)}
    &\sim v\,\mathrm{diag}
    (e^{i\theta},e^{i\theta},e^{i\theta},e^{-2i\theta}),\\
    U_{\rm A}^{(2)}(\theta)
    &=\exp\left(\frac{3i\theta}{8}T_{15}\right),\\
    A_{\theta,{\rm A}}^{(2)}
    &\longrightarrow\frac38 T_{15}.
\end{align}
The two Alice configurations carry the same PQ winding
$\omega=1/4$ but have different asymptotic gauge fields.

\subsection{Possible splitting channels}

The ordinary global string has PQ winding $\omega=1$
and asymptotic fields
\begin{align}
    S_{\rm G}\sim ve^{i\theta}\mathbb1_4,
    \qquad
    A_{\theta,{\rm G}}=0.
\end{align}
A possible splitting channel consists of three Alice
strings of the first configuration and one of the second.
Their asymptotic fields satisfy
\begin{align}
    S_{\rm G}
    &=\frac{1}{v^3}S_{\rm A}^3S_{\rm A}^{(2)},\\
    0&=3A_{\theta,{\rm A}}+A_{\theta,{\rm A}}^{(2)}.
\end{align}
Similarly, a center string with $\omega=1/2$ admits a candidate splitting channel
into one Alice string of each configuration:
\begin{align}
    S_{\rm C}
    &=\frac{1}{v}S_{\rm A}S_{\rm A}^{(2)},\\
    A_{\theta,{\rm C}}
    &=A_{\theta,{\rm A}}+A_{\theta,{\rm A}}^{(2)}.
\end{align}
The scalar products are written in the gauge
$\langle S\rangle=v\mathbb1_4$; their gauge-covariant
expressions are obtained by inserting
$\langle S\rangle^{-1}$ between adjacent scalar matrices.
These relations show that the daughter strings reproduce
the asymptotic scalar winding and gauge field of the
parent strings, rather than describing the full fields
of spatially separated strings.

The choice of the two Alice configurations can be understood
from their gauge holonomies. Two copies of the first
configuration with the same orientation give
$U_{\rm A}(2\pi)^2=-i\mathbf{1}_4$, whereas the parent center string
has $U_{\rm C}(2\pi)=i\mathbf{1}_4$. The second Alice configuration
has $U_{\rm A}^{(2)}(2\pi)=-U_{\rm A}(2\pi)$, so the product
$U_{\rm A}(2\pi)U_{\rm A}^{(2)}(2\pi)=i\mathbf{1}_4$ reproduces the
holonomy of the parent string.

As discussed for the $SU(3)$ model, the leading logarithmic
tension is proportional to $\omega^2$.
For the global-string channel, the sum of the squared
daughter windings is $4(1/4)^2=1/4$, compared with the
parent value of $1$.
For the center-string channel, it is $2(1/4)^2=1/8$,
compared with the parent value of $1/4$.

Since all daughter strings carry windings of the same sign,
the leading long-range PQ interaction is repulsive.
Increasing their separation therefore lowers the leading
PQ gradient energy.
These results support the proposed splitting channels,
although their dynamical realization remains to be
established through numerical simulations that account
for short-range interactions and core dynamics.

\section{Conclusions and discussion}
\label{sec:conclusions}

We have revisited the string configurations in Lazarides--Shafi axion models, distinguishing center strings from Alice strings. After reviewing the $SU(2)$ adjoint-Higgs model, we formulated the $SU(N)$ model and its vacuum structure for general $N$, obtaining $\mathcal{M}_N\simeq U(N)/O(N)$ with $\pi_1(\mathcal{M}_N)=\mathbb{Z}$. We then studied explicit $SU(3)$ and $SU(4)$ string configurations, derived the radial profile equations and the leading logarithmic string tensions, and constructed possible splitting channels consistent with the asymptotic scalar and gauge fields.

The distinction between center and Alice strings is particularly important for even $N$. In the $SU(3)$ model, both configurations carry the minimal PQ winding $\omega=1/3$, corresponding to a unit winding of the QCD axion phase. In the $SU(4)$ model, however, the minimal center string carries $\omega=1/2$, corresponding to two units of QCD axion winding, whereas the Alice string carries $\omega=1/4$, corresponding to only one. The Alice-string gauge path ends at a noncentral element whose square lies in the center and whose conjugation acts nontrivially on the unHiggsed gauge generators. This allows the scalar configuration to close with a smaller PQ winding than is possible through a center endpoint alone. Consequently, incomplete vacuum identification by the center does not, by itself, establish that the domain wall problem remains unresolved.

We also examined how higher-winding strings may split into lower-winding configurations. In the $SU(3)$ model, an ordinary global string admits a candidate channel into one center string and two Alice strings. In the $SU(4)$ model, we constructed channels in which an ordinary global string splits into four Alice strings and a center string splits into two. The daughter configurations reproduce the scalar winding and asymptotic gauge field of the parent. Since the leading logarithmic tension is proportional to the square of the PQ winding, separating the daughter strings lowers the long-distance PQ gradient energy. These observations support the proposed splitting channels, although they do not establish a dynamical instability of the parent strings. If such splitting occurs efficiently, the resulting Alice strings would each carry a single QCD domain wall, providing a possible route to the disappearance of the string--wall network even in the $SU(4)$ model.

The winding structure can be generalized to arbitrary $N$.  
The vacuum manifold is $U(N)/O(N)$, with $\pi_1(U(N)/O(N))=\mathbb{Z}$. The minimal winding corresponds to a unit winding of $\det S$, or equivalently a PQ winding of $1/N$, and can be represented asymptotically by $S\sim v\,\mathrm{diag}(1,\ldots,1,e^{i\theta})$. In contrast, because a center element acts on $S$ through its square, the smallest positive PQ winding realized by a center string is $1/N$ for odd $N$ and $2/N$ for even $N$. For the QCD anomaly coefficient $N$ considered here, these windings correspond to one and two units of the QCD axion phase, respectively. Thus, the distinction between Alice and center strings illustrated by the $SU(3)$ and $SU(4)$ examples extends to general $N$.

Several questions remain before the cosmological viability of this mechanism can be established. Although the leading logarithmic tensions suggest energetically favorable splitting channels, they do not establish whether the corresponding strings are dynamically unstable or whether splitting occurs on cosmologically relevant timescales. 
A detailed study of string stability and network evolution, including the effects of the QCD-induced axion potential, is therefore needed. The matter sector also requires care: additional gauge anomalies can affect the axion potential, as illustrated by the $SU(2)$ example, while the symmetric-tensor construction considered here permits cancellation of the additional gauge anomaly. 
Our results highlight the importance of including Alice strings,
alongside center strings, when assessing the viability of the
Lazarides--Shafi mechanism.

The vacuum manifolds in Table~\ref{tab:homotopy-MN} also admit monopoles, whose
topological charges are classified by $\pi_2(\mathcal{M}_N)$.
The charge group is $\mathbb{Z}$ for $N=2$ and $\mathbb{Z}_2$
for $N\geq 3$. The interplay between monopoles and Alice strings
has been investigated for $N=2$ in Ref.~\cite{Nitta:2020ggi}. A natural question in the
present family is how an Alice string acts on the monopole
charge as $N$ varies.
The $N=2$ case is especially interesting because the Alice string is topologically Alice \cite{Benson:2004ue}: transporting an integer monopole charge around the Alice string reverses its sign, $q_{\rm m}\to -q_{\rm m}$. This gives a topological realization of the Alice property through the nontrivial action of the string on the monopole charge. For $N\geq3$, on the other hand, the monopole charge takes values in $\mathbb Z_2$, for which the simple sign reversal is invisible. It would therefore be interesting to determine whether the Alice strings for $N=3$, $N=4$, and higher $N$ exhibit a nontrivial topological Alice property in a more general sense, for example through their action on higher homotopy groups or through the corresponding Abe homotopy structure \cite{Kobayashi:2011xb}. We leave a systematic analysis of the monopoles and their topological influence by Alice strings for future work.

The third homotopy groups in Table~\ref{tab:homotopy-MN} also imply nontrivial three-dimensional texture sectors: $\pi_3({\cal M}_2) \simeq \mathbb Z$, $\pi_3({\cal M}_3)\simeq \mathbb Z_4$, and $\pi_3({\cal M}_N)\simeq \mathbb Z_2$ for $N\geq4$. Thus the corresponding nonlinear sigma models admit integer-, $\mathbb Z_4$-, and $\mathbb Z_2$-valued three-dimensional Skyrmion-like configurations, respectively. Whether such configurations survive as stable or metastable objects once the full gauge dynamics is included is another interesting question. The monopole sector may also have cosmological applications. In the $N=2$ model~\cite{Sato:2018nqy}, hidden monopoles constitute a component of dark matter together with the axion. This motivates investigating whether the $\mathbb Z_2$ monopoles naturally appearing for $N\geq3$ in the present class of models can likewise play a role as dark-sector relics or dark-matter candidates.
\begin{table}[t]
\centering
\begin{tabular}{c|cccc}
\hline
$N$
& $\pi_1({\cal M}_N)$
& $\pi_2({\cal M}_N)$
& $\pi_3({\cal M}_N)$
& $\pi_4({\cal M}_N)$
\\
\hline
$2$       & $\mathbb{Z}$ & $\mathbb{Z}$   & $\mathbb{Z}$   & $\mathbb{Z}_2$ \\
$3$       & $\mathbb{Z}$ & $\mathbb{Z}_2$ & $\mathbb{Z}_4$ & $0$ \\
$4$       & $\mathbb{Z}$ & $\mathbb{Z}_2$ & $\mathbb{Z}_2$ & $\mathbb{Z}$ \\
$N\geq 5$ & $\mathbb{Z}$ & $\mathbb{Z}_2$ & $\mathbb{Z}_2$ & $0$ \\
\hline
\end{tabular}
\caption{Low-degree homotopy groups of ${\cal M}_N \simeq U(N)/O(N)$.}
\label{tab:homotopy-MN}
\end{table}

\section*{Acknowledgements}
M.S. would like to thank Hitoshi Murayama for his insightful question during DPF 2026 at Fermilab, which motivated our detailed study of topological defects in the $SU(N)$ Lazarides--Shafi axion model.
M.S. also thanks Gongjun Choi, Lukas Treuer, Wei Xue, and Wen Yin for useful discussions at the workshop ``Cosmology at the Pati''.
M.S. also grateful to the seminar participants at the University
of Minnesota for their useful comments and discussions.
This work is supported in part by JSPS Grant-in-Aid for Scientific Research KAKENHI Grant No. JP22H01221(MN) and JP23K22492(MN), and 
JP25K17394 (RY), and 
by the WPI program ``Sustainability with Knotted Chiral Meta Matter (WPI-SKCM$^2$)'' at Hiroshima University (MN). 
M.S. is supported in part by the Department of Energy under Grant No. DE-SC0011842 at the University of Minnesota.

\appendix

\section{The $SO(3)$ Alice string}
\label{app:alice}

We consider an $SO(3)$ gauge theory with a real scalar field $\Phi$
transforming in the five-dimensional representation,
\begin{align}
    \Phi \to R\Phi R^T,
\end{align}
where $R\in SO(3)$ can be written as
$R=\exp(\alpha_a J^a)$, with $a=1,2,3$ and real parameters $\alpha_a$.
We use the generators
\begin{align}
    J^1 &=
    \begin{pmatrix}
        0 & 0 & 0\\
        0 & 0 & -1\\
        0 & 1 & 0
    \end{pmatrix},
    &
    J^2 &=
    \begin{pmatrix}
        0 & 0 & 1\\
        0 & 0 & 0\\
        -1 & 0 & 0
    \end{pmatrix},
    &
    J^3 &=
    \begin{pmatrix}
        0 & -1 & 0\\
        1 & 0 & 0\\
        0 & 0 & 0
    \end{pmatrix}.
\end{align}
Here, $\Phi$ is represented by a real symmetric traceless $3\times3$
matrix. We assume that the scalar potential gives rise to the vacuum
expectation value
\begin{align}
    \langle\Phi\rangle =
    \begin{pmatrix}
        v & 0 & 0\\
        0 & v & 0\\
        0 & 0 & -2v
    \end{pmatrix}.
\end{align}
The unHiggsed gauge group is determined by the condition
$R\langle\Phi\rangle R^T=\langle\Phi\rangle$, which gives
\begin{align}
    U(1)\rtimes\mathbb{Z}_2\simeq O(2).
\end{align}
The unHiggsed $U(1)$ consists of rotations in the plane spanned by the
first two coordinate axes, with elements $\exp(\alpha J^3)$.
In addition, the rotation $h=\exp(\pi J^2)$ generates an unbroken
$\mathbb{Z}_2$ subgroup. These transformations do not commute in general,
\begin{align}
    \exp(\alpha J^3)h\neq h\exp(\alpha J^3),
\end{align}
so the unbroken group is the semidirect product
$U(1)\rtimes\mathbb{Z}_2$, isomorphic to $O(2)$.

The first homotopy group of the vacuum manifold is
\begin{align}
    \pi_1(SO(3)/O(2))
    =\pi_1(\mathbb{RP}^2)
    =\mathbb{Z}_2.
\end{align}
Here, $\mathbb{RP}^2$ is the space of unoriented lines through the
origin in $\mathbb{R}^3$. Equivalently, it is obtained from $S^2$ by
identifying antipodal points, $\mathbf e\sim-\mathbf e$.
Every closed loop on $S^2$ can be contracted to a point, so its first
homotopy group is trivial. In $\mathbb{RP}^2$, however, a path on $S^2$
from $\mathbf e$ to $-\mathbf e$ becomes a closed loop that cannot be
contracted to a point. This loop represents the nontrivial element of
$\mathbb{Z}_2$.

The corresponding vortex/string has the asymptotic scalar configuration
\begin{align}
    \Phi(\theta)
    =r(\theta)\langle\Phi\rangle r(\theta)^T,
    \qquad
    r(\theta)=\exp\left(\frac{\theta}{2}J^2\right),
\end{align}
where $\theta$ is the polar angle around the string and
$r(2\pi)=h\in O(2)$. As $\theta$ varies, the vacuum configuration
rotates, and the unHiggsed generator is transported as
\begin{align}
    J^3(\theta)=r(\theta)J^3r(\theta)^T.
\end{align}
The generator therefore changes sign after one circuit around the string,
\begin{align}
    J^3(2\pi)=-J^3.
\end{align}
This configuration is known as an Alice string, evoking Lewis Carroll's
\emph{Through the Looking-Glass}. A change in the sign convention for
the generator does not affect gauge-invariant quantities at a fixed
point.

An interesting effect arises when two particles carrying the same
positive charge under the unHiggsed $U(1)$ are initially placed near
one another, and one of them is transported once around the Alice
string. The charge of the transported particle changes sign relative
to that of the stationary particle, leaving one positively charged
particle and one negatively charged particle.
Nevertheless, the total $U(1)$ charge, measured by Gauss's law, must be
conserved. The apparent loss of charge from the particles is
compensated by charge carried by the Alice string, so charge is
conserved in the combined system of particles and strings.
This illustrates that the notion of charge becomes more subtle in
the presence of Alice strings. The nonlocal charge carried by the
string is known as \emph{Cheshire charge}~\cite{Alford:1990mk}.
For further discussion, see, for example, Erick J. Weinberg's
textbook~\cite{Weinberg:2012pjx}.

\section{Radial profiles of the vortex solutions}
\label{app:profile}
\subsection{The $SU(3)$ model}
We consider the cylindrically symmetric ansatz,
\begin{align}
S&=v\,\mathrm{diag}
\left(f_1(r)e^{in_1\theta},
f_1(r)e^{in_1\theta},
f_2(r)e^{in_2\theta}\right),\\
A_r&=0,\qquad
A_\theta=\frac{1-g_1(r)}{6}
\mathrm{diag}(1,1,-2),
\end{align}
where $n_1,n_2\in\mathbb Z$. Here, $A_r$ and $A_\theta$ are the coordinate components of the gauge connection in polar coordinates,
$A=A_r\,dr+A_\theta\,d\theta$.
We use the convention
\begin{align}
D_\mu S=\partial_\mu S-i(A_\mu S+SA_\mu^T),
\end{align}
with the gauge coupling appearing in the gauge kinetic term.

For a straight string, the energy per unit length is
\begin{align}
T=2\pi\int_0^{R_{\rm IR}} r\,dr\,
\left[\mathcal E(r)-\mathcal E_{\rm vac}\right],
\end{align}
where $R_{\rm IR}$ is an infrared cutoff. Defining
\begin{align}
a(r)&=-1+3n_1+g_1(r),\\
b(r)&=2+3n_2-2g_1(r),
\end{align}
the energy density is
\begin{align}
\mathcal E={}&
v^2\left[2(f_1')^2+(f_2')^2\right]
-m^2v^2(2f_1^2+f_2^2)
\nonumber\\
&+\lambda v^4(2f_1^2+f_2^2)^2
+\lambda'v^4(2f_1^4+f_2^4)
\nonumber\\
&+\frac{v^2}{9r^2}
\left(2f_1^2a^2+f_2^2b^2\right)
+\frac{(g_1')^2}{6g_c^2r^2}.
\end{align}
In this expression, primes denote derivatives with respect to $r$. The vacuum condition gives
\begin{align}
v^2=\frac{m^2}{2(3\lambda+\lambda')}.
\end{align}

Introducing the dimensionless quantities
\begin{align}
\rho=mr,\qquad
\alpha=\frac{v^2}{m^2},\qquad
\widetilde{\mathcal E}=\frac{\mathcal E}{m^4},
\end{align}
we obtain
\begin{align}
\rho\widetilde{\mathcal E}={}&
\rho\alpha\left[2(f_1')^2+(f_2')^2\right]
-\rho\alpha(2f_1^2+f_2^2)
\nonumber\\
&+\rho\lambda\alpha^2(2f_1^2+f_2^2)^2
+\rho\lambda'\alpha^2(2f_1^4+f_2^4)
\nonumber\\
&+\frac{\alpha}{9\rho}
\left(2f_1^2a^2+f_2^2b^2\right)
+\frac{(g_1')^2}{6g_c^2\rho},
\end{align}
where primes now denote derivatives with respect to $\rho$.

Varying the energy functional yields
\begin{align}
f_1''+\frac{f_1'}{\rho}
&=-f_1
+2\lambda\alpha(2f_1^2+f_2^2)f_1
+2\lambda'\alpha f_1^3
+\frac{a^2}{9\rho^2}f_1,\\
f_2''+\frac{f_2'}{\rho}
&=-f_2
+2\lambda\alpha(2f_1^2+f_2^2)f_2
+2\lambda'\alpha f_2^3
+\frac{b^2}{9\rho^2}f_2,\\
g_1''-\frac{g_1'}{\rho}
&=\frac{4}{3}g_c^2\alpha
\left(f_1^2a-f_2^2b\right).
\end{align}

At the string core, regularity requires
\begin{align}
f_i(0)=0\quad &(n_i\neq0),\\
f_i'(0)=0\quad &(n_i=0).
\end{align}
A component with nonzero winding must vanish at the origin, whereas an unwound component may remain nonzero. Regularity of the gauge connection requires
\begin{align}
g_1(\rho)=1+O(\rho^2)
\qquad (\rho\to0).
\end{align}

Far from the core, the scalar profiles approach the vacuum,
\begin{align}
f_1,f_2\to1.
\end{align}
The asymptotic gauge field minimizes the angular gradient energy. Equivalently, the gauge-field equation requires
\begin{align}
a(\infty)=b(\infty),
\end{align}
which gives
\begin{align}
g_1(\infty)=1-n_1+n_2.
\end{align}
Consequently,
\begin{align}
D_\theta S\longrightarrow i\omega S,
\qquad
\omega=\frac{2n_1+n_2}{3}.
\end{align}
Thus, the gauge field removes the relative angular gradients among the scalar components, while the common PQ gradient remains.

The resulting long-distance contribution to the tension is
\begin{align}
T(R_{\rm IR})=6\pi v^2\omega^2\log(m R_{\rm IR})+T_{\rm finite},
\end{align}
where $T_{\rm finite}$ contains the finite contribution from the radial profiles. In a cosmological setting, one may take $R_{\rm IR}\sim H^{-1}$. The corresponding dimensionless tension,
$\widetilde T=T/m^2$, is
\begin{align}
\widetilde T
=6\pi\alpha\omega^2\log\rho_{\rm max}
+\widetilde T_{\rm finite},
\qquad
\rho_{\rm max}=m R_{\rm IR}.
\end{align}

For $n_1=n_2$, the asymptotic gauge field vanishes. The ordinary global string is obtained by taking $f_1=f_2$ and $g_1=1$ throughout the profile.

\subsection{The $SU(4)$ model}
We follow the same procedure as in the $SU(3)$ model, using the same conventions for the gauge connection and covariant derivative. The vacuum expectation value is now
\begin{align}
\langle S\rangle=v\mathbb1_4,
\qquad
v^2=\frac{m^2}{2(4\lambda+\lambda')}.
\end{align}
To describe the different winding configurations, we consider the diagonal ansatz
\begin{align}
S&=v\,\mathrm{diag}
\left(f_1(r)e^{in_1\theta},
f_2(r)e^{in_2\theta},
f_3(r)e^{in_3\theta},
f_4(r)e^{in_4\theta}\right),\\
A_r&=0,\qquad
A_\theta=\mathrm{diag}(a_1(r),a_2(r),a_3(r),a_4(r)),
\qquad
\sum_{i=1}^4a_i=0,
\end{align}
where $n_i\in\mathbb Z$ and $A_\theta$ is the coordinate component of the gauge connection.

With $\rho=mr$, $\alpha=v^2/m^2$, and
$q_i=n_i-2a_i$, the dimensionless energy density is
\begin{align}
\widetilde{\mathcal E}
={}&\alpha\sum_{i=1}^4(f_i')^2
-\alpha\sum_{i=1}^4f_i^2
+\lambda\alpha^2\left(\sum_{i=1}^4f_i^2\right)^2
+\lambda'\alpha^2\sum_{i=1}^4f_i^4
\nonumber\\
&+\frac{\alpha}{\rho^2}\sum_{i=1}^4f_i^2q_i^2
+\frac{1}{g_c^2\rho^2}\sum_{i=1}^4(a_i')^2,
\end{align}
where primes denote derivatives with respect to $\rho$. The tension is obtained by integrating this expression after subtracting the vacuum energy density.

The profile equations take the compact form
\begin{align}
f_i''+\frac{f_i'}{\rho}
&=-f_i
+2\lambda\alpha\left(\sum_{j=1}^4f_j^2\right)f_i
+2\lambda'\alpha f_i^3
+\frac{q_i^2}{\rho^2}f_i,\\
a_i''-\frac{a_i'}{\rho}
&=-2g_c^2\alpha
\left[
f_i^2q_i-\frac14\sum_{j=1}^4f_j^2q_j
\right].
\end{align}
The subtraction in the second equation implements the tracelessness constraint.

As in the $SU(3)$ case, regularity requires
$f_i(0)=0$ for wound components and $f_i'(0)=0$ for unwound components, together with $a_i=O(\rho^2)$ near the origin. Far from the core, $f_i\to1$, and the gauge field removes the relative angular gradients:
\begin{align}
a_i(\infty)=\frac{n_i-\omega}{2},
\qquad
\omega=\frac14\sum_{i=1}^4n_i.
\end{align}
Consequently, $D_\theta S\to i\omega S$, and the tension has the asymptotic form
\begin{align}
T(R)=8\pi v^2\omega^2\log(mR)+T_{\rm finite}.
\end{align}
Equivalently,
\begin{align}
\widetilde T
=8\pi\alpha\omega^2\log\rho_{\max}
+\widetilde T_{\rm finite},
\qquad
\rho_{\max}=mR.
\end{align}
In a cosmological setting, the infrared cutoff may be taken to be of order the Hubble radius.

\section{Interaction energy}
\label{app:interaction}

We consider $m$ well-separated strings located at positions
$\mathbf{x}_X$ in the plane transverse to the strings in the $SU(N)$ model.
We denote the isolated scalar and gauge-field configurations
of the $X$-th string by $S_X$ and $A_i^{(X)}$, respectively,
and introduce
\begin{align}
    r_X=|\mathbf{x}-\mathbf{x}_X|,
    \qquad
    \theta_X=\arg\left[(x-x_X)+i(y-y_X)\right].
\end{align}
We approximate the combined configuration of
$m$ well-separated strings by the ansatz
\begin{align}
    S(\mathbf{x})
    &=\frac{1}{v^{m-1}}
    \prod_{X=1}^{m}S_X(r_X,\theta_X),\\
    A_i(\mathbf{x})
    &=\sum_{X=1}^{m}A_i^{(X)}(r_X,\theta_X).
\end{align}
Here, $S_X$ and $A_i^{(X)}$ denote the isolated
scalar and gauge-field configurations of the
$X$-th string, respectively.
The ansatz is constructed so that the combined
configuration reproduces the total winding
far from the string cores.
The interaction energy per unit length is defined as
the difference between the tension of the combined
configuration $(S,A_i)$ and the sum of the tensions
of the isolated strings,
\begin{align}
    T_I=T[S,A_i]-\sum_{X=1}^m T[S_X,A_i^{(X)}].
\end{align}
Here, all tensions are evaluated with the same
infrared cutoff.

As we show below, the leading interaction energy
depends on the pairwise separations
\begin{align}
    r_{XY}=|\mathbf{x}_X-\mathbf{x}_Y|.
\end{align}
A decrease (increase) in the interaction energy
with increasing $r_{XY}$ corresponds to a
repulsive (attractive) force between the strings.

To determine the leading long-range interaction, we consider
strings whose separation is much larger than their characteristic
core sizes.
Far from the string cores, the gauge fields cancel the phase
gradients along the gauged directions, while the overall phase
remains unscreened.
Consequently, the leading long-range contribution to the
interaction energy arises from the gradients of the overall
phase of $S$.

At shorter separations, comparable to the inverse masses of
the relevant massive gauge bosons, gauge-field interactions
may become important.
For example, partial cancellation of oppositely directed gauge
fluxes can produce an attractive contribution to the interaction.
Such effects, as well as the deformation and overlap of the
string cores, are not captured by the present approximation.

Our estimate therefore does not by itself establish whether
a given string is unstable to splitting into other strings,
as this also depends on the behavior at small separations.
Nevertheless, our analytic estimate of the long-range interaction provides useful
guidance for investigating string stability and identifying
possible splitting channels.

We define the overall phase winding of each string by
\begin{align}
    \frac{1}{N}\arg\det S_X
    =\omega_X\theta_X,
\end{align}
where $\omega_X$ denotes the global winding number
of the $X$-th string.
The overall phase of the combined configuration
is then given asymptotically by the sum of
the individual phases.
Consequently, the covariant derivative becomes
\begin{align}
    D_i S
    \simeq
    i\left(
        \sum_{X=1}^m
        \omega_X\partial_i\theta_X
    \right)S.
\end{align}
Using $\mathrm{tr}(S^\dagger S)\simeq Nv^2$,
we obtain the leading long-range contribution
to the interaction energy,
\begin{align}
    T_I
    &\simeq
    2Nv^2\sum_{X<Y}
    \omega_X\omega_Y I_{XY},
    \label{eq:interaction-energy}\\
    I_{XY}
    &\equiv
    \int_{\Omega_\rho}d^2x\,
    \nabla\theta_X\cdot\nabla\theta_Y,
    \label{eq:interaction-integral}
\end{align}
where we introduce the infrared cutoff region
\begin{align}
    \Omega_\rho
    =\{\mathbf{x}\in\mathbb{R}^2:
    |\mathbf{x}|<\rho\}.
\end{align}
We take $\rho$ to be much larger than the
separations between the strings and their
distances from the origin.

To evaluate $I_{XY}$, it is convenient to introduce
the logarithmic functions
\begin{align}
    u_X(\mathbf{x})
    =\log\frac{r_X}{\rho}.
\end{align}
In polar coordinates centered on the $X$-th string,
we have
\begin{align}
    \nabla u_X
    &=\frac{\mathbf{e}_{r_X}}{r_X},~
    \nabla\theta_X=\frac{\mathbf{e}_{\theta_X}}{r_X},
\end{align}
where $\mathbf{e}_{r_X}$ and
$\mathbf{e}_{\theta_X}$ are the radial and
azimuthal unit vectors, respectively.
Since
$\mathbf{e}_z\times\mathbf{e}_{r_X}
=\mathbf{e}_{\theta_X}$,
we obtain
\begin{align}
    \nabla\theta_X
    =\mathbf{e}_z\times\nabla u_X,
\end{align}
where $\mathbf{e}_z$ is the unit vector
perpendicular to the transverse plane.
It follows that
\begin{align}
    \nabla\theta_X\cdot\nabla\theta_Y
    =\nabla u_X\cdot\nabla u_Y,
\end{align}
and hence
\begin{align}
    I_{XY}
    =\int_{\Omega_\rho}d^2x\,
    \nabla u_X\cdot\nabla u_Y.
\end{align}

Applying Green's first identity, we find
\begin{align}
    I_{XY}
    &=
    \oint_{\partial\Omega_\rho}
    d\ell\,u_X\partial_n u_Y
    -
    \int_{\Omega_\rho}d^2x\,
    u_X\nabla^2u_Y,
    \label{eq:interaction-green}
\end{align}
where $\partial_n$ denotes the outward
normal derivative on the boundary
$\partial\Omega_\rho$.

The logarithmic function satisfies
\begin{align}
    \nabla^2u_Y
    =2\pi\delta^{(2)}
    (\mathbf{x}-\mathbf{x}_Y).
\end{align}
Therefore, the second term in
Eq.~\eqref{eq:interaction-green} gives
\begin{align}
    -\int_{\Omega_\rho}d^2x\,
    u_X\nabla^2u_Y
    &=-2\pi u_X(\mathbf{x}_Y)
    \notag\\
    &=2\pi\log\frac{\rho}{r_{XY}}.
    \label{eq:interaction-log}
\end{align}
This logarithmic term is responsible for
the leading long-range interaction.

We next evaluate the boundary contribution.
Introducing complex coordinates,
\begin{align}
    z&=x+iy=re^{i\theta},
    &
    z_X&=x_X+iy_X=a_Xe^{i\phi_X},
\end{align}
we can express $u_X$ as
\begin{align}
    u_X(r,\theta)
    &=
    \log\frac{|z-z_X|}{\rho}
    \notag\\
    &=
    \log\frac{r}{\rho}
    +\mathrm{Re}\log
    \left(1-\frac{z_X}{z}\right).
\end{align}
For $r>a_X$, expanding the logarithm yields
\begin{align}
    u_X(r,\theta)
    =
    \log\frac{r}{\rho}
    -
    \sum_{n=1}^{\infty}
    \frac{1}{n}
    \left(\frac{a_X}{r}\right)^n
    \cos[n(\theta-\phi_X)].
\end{align}
Similarly,
\begin{align}
    \partial_r u_Y
    =
    \frac{1}{r}
    +
    \sum_{n=1}^{\infty}
    \frac{a_Y^n}{r^{n+1}}
    \cos[n(\theta-\phi_Y)].
\end{align}

On the circular boundary $r=\rho$,
we have $\partial_n=\partial_r$
and $d\ell=\rho\,d\theta$.
Using the orthogonality relation
\begin{align}
    &\int_0^{2\pi}d\theta\,
    \cos[n(\theta-\phi_X)]
    \cos[n'(\theta-\phi_Y)]
    \notag\\
    &\qquad=
    \pi\delta_{nn'}
    \cos[n(\phi_X-\phi_Y)],
\end{align}
we obtain
\begin{align}
    &\oint_{\partial\Omega_\rho}
    d\ell\,u_X\partial_nu_Y
    \notag\\
    &=
    -\pi\sum_{n=1}^{\infty}
    \frac{1}{n}
    \left(\frac{a_Xa_Y}{\rho^2}\right)^n
    \cos[n(\phi_X-\phi_Y)]
    \notag\\
    &=
    \pi\log\left|
    1-\frac{z_X\bar z_Y}{\rho^2}
    \right|.
    \label{eq:interaction-boundary}
\end{align}
For $a_X,a_Y\ll\rho$, this contribution
is suppressed by powers of
$a_Xa_Y/\rho^2$ and vanishes
in the limit $\rho\to\infty$
at fixed string positions.

Combining Eqs.~\eqref{eq:interaction-log}
and \eqref{eq:interaction-boundary}, we find
\begin{align}
    I_{XY}
    &=
    2\pi\log\frac{\rho}{r_{XY}}
    +
    \pi\log\left|
    1-\frac{z_X\bar z_Y}{\rho^2}
    \right|
    \notag\\
    &\simeq
    2\pi\log\frac{\rho}{r_{XY}}.
    \label{eq:interaction-final}
\end{align}
Thus, the leading interaction energy is
\begin{align}
    T_I\simeq
    4N\pi v^2
    \sum_{X<Y}\omega_X\omega_Y
    \log\frac{\rho}{r_{XY}}.
    \label{eq:interaction-result}
\end{align}

For a pair of strings, the radial force
per unit length is therefore
\begin{align}
    F_{XY}
    &=-\frac{\partial T_I^{(XY)}}
    {\partial r_{XY}}
    \notag\\
    &\simeq
    \frac{4N\pi v^2\omega_X\omega_Y}
    {r_{XY}}.
\end{align}
Consequently, strings with winding numbers
of the same sign repel each other,
whereas strings with opposite winding
numbers attract.

For the candidate splitting channels considered in the main text,
all daughter strings carry PQ windings of the same sign.
In the well-separated regime, increasing their separation
therefore lowers the leading PQ gradient energy.
Whether the parent string actually splits depends on the core
structure and the interactions at short distances.

\bibliography{ref}

\providecommand{\href}[2]{#2}\begingroup\begin{thebibliography}{99}

\bibitem{Peccei:1977hh}
R.~D. Peccei and H.~R. Quinn, ``{{CP Conservation in the Presence of
  Instantons}},''\href{https://doi.org/10.1103/PhysRevLett.38.1440}{ {Phys.
  Rev. Lett.} {\bf 38} (1977) 1440--1443}.

\bibitem{Peccei:1977ur}
R.~D. Peccei and H.~R. Quinn, ``{{Constraints Imposed by CP Conservation in the
  Presence of Instantons}},''\href{https://doi.org/10.1103/PhysRevD.16.1791}{
  {Phys. Rev. D} {\bf 16} (1977) 1791--1797}.

\bibitem{Weinberg:1977ma}
S.~Weinberg, ``{{A New Light
  Boson?}},''\href{https://doi.org/10.1103/PhysRevLett.40.223}{ {Phys. Rev.
  Lett.} {\bf 40} (1978) 223--226}.

\bibitem{Wilczek:1977pj}
F.~Wilczek, ``{{Problem of Strong $P$ and $T$ Invariance in the Presence of
  Instantons}},''\href{https://doi.org/10.1103/PhysRevLett.40.279}{ {Phys. Rev.
  Lett.} {\bf 40} (1978) 279--282}.

\bibitem{Kawasaki:2013ae}
M.~Kawasaki and K.~Nakayama, ``{{Axions: Theory and Cosmological
  Role}},''\href{https://doi.org/10.1146/annurev-nucl-102212-170536}{ {Ann.
  Rev. Nucl. Part. Sci.} {\bf 63} (2013) 69--95},
  [\href{https://arxiv.org/abs/1301.1123}{arXiv:1301.1123 [hep-ph]}].

\bibitem{DiLuzio:2020wdo}
L.~Di~Luzio, M.~Giannotti, E.~Nardi, and L.~Visinelli, ``{{The landscape of QCD
  axion models}},''\href{https://doi.org/10.1016/j.physrep.2020.06.002}{ {Phys.
  Rept.} {\bf 870} (2020) 1--117},
  [\href{https://arxiv.org/abs/2003.01100}{arXiv:2003.01100 [hep-ph]}].

\bibitem{Zeldovich:1974uw}
Y.~B. Zeldovich, I.~Y. Kobzarev, and L.~B. Okun, ``{{Cosmological Consequences
  of the Spontaneous Breakdown of Discrete Symmetry}},''{ {Zh. Eksp. Teor.
  Fiz.} {\bf 67} (1974) 3--11}.

\bibitem{Sikivie:1982qv}
P.~Sikivie, ``{{Of Axions, Domain Walls and the Early
  Universe}},''\href{https://doi.org/10.1103/PhysRevLett.48.1156}{ {Phys. Rev.
  Lett.} {\bf 48} (1982) 1156--1159}.

\bibitem{Hiramatsu:2010yn}
T.~Hiramatsu, M.~Kawasaki, and K.~Saikawa, ``{{Evolution of String-Wall
  Networks and Axionic Domain Wall
  Problem}},''\href{https://doi.org/10.1088/1475-7516/2011/08/030}{ {JCAP} {\bf
  08} (2011) 030}, [\href{https://arxiv.org/abs/1012.4558}{arXiv:1012.4558
  [astro-ph.CO]}].

\bibitem{Hiramatsu:2012sc}
T.~Hiramatsu, M.~Kawasaki, K.~Saikawa, and T.~Sekiguchi, ``{{Axion cosmology
  with long-lived domain
  walls}},''\href{https://doi.org/10.1088/1475-7516/2013/01/001}{ {JCAP} {\bf
  01} (2013) 001}, [\href{https://arxiv.org/abs/1207.3166}{arXiv:1207.3166
  [hep-ph]}].

\bibitem{Lazarides:1982tw}
G.~Lazarides and Q.~Shafi, ``{{Axion Models with No Domain Wall
  Problem}},''\href{https://doi.org/10.1016/0370-2693(82)90506-8}{ {Phys. Lett.
  B} {\bf 115} (1982) 21--25}.

\bibitem{Kibble:1982ae}
T.~W.~B. Kibble, G.~Lazarides, and Q.~Shafi, ``{{Strings in
  SO(10)}},''\href{https://doi.org/10.1016/0370-2693(82)90829-2}{ {Phys. Lett.
  B} {\bf 113} (1982) 237--239}.

\bibitem{Vilenkin:1982ks}
A.~Vilenkin and A.~E. Everett, ``{{Cosmic Strings and Domain Walls in Models
  with Goldstone and PseudoGoldstone
  Bosons}},''\href{https://doi.org/10.1103/PhysRevLett.48.1867}{ {Phys. Rev.
  Lett.} {\bf 48} (1982) 1867--1870}.

\bibitem{Kibble:1982dd}
T.~W.~B. Kibble, G.~Lazarides, and Q.~Shafi, ``{{Walls Bounded by
  Strings}},''\href{https://doi.org/10.1103/PhysRevD.26.435}{ {Phys. Rev. D}
  {\bf 26} (1982) 435}.

\bibitem{Everett:1982nm}
A.~E. Everett and A.~Vilenkin, ``{{Left-right Symmetric Theories and Vacuum
  Domain Walls and
  Strings}},''\href{https://doi.org/10.1016/0550-3213(82)90135-3}{ {Nucl. Phys.
  B} {\bf 207} (1982) 43--53}.

\bibitem{Makinen:2018ltj}
J.~T. M{\"a}kinen, V.~V. Dmitriev, J.~Nissinen, J.~Rysti, G.~E. Volovik, A.~N.
  Yudin, K.~Zhang, and V.~B. Eltsov, ``{{Half-quantum vortices and walls
  bounded by strings in the polar-distorted phases of topological
  superfluid$^{3}$He}},''\href{https://doi.org/10.1038/s41467-018-08204-8}{
  {Nature Commun.} {\bf 10} (2019) no.~1, 237},
  [\href{https://arxiv.org/abs/1807.04328}{arXiv:1807.04328 [cond-mat.other]}].

\bibitem{Volovik:2020zqc}
G.~E. Volovik and K.~Zhang, ``{{String monopoles, string walls, vortex
  skyrmions, and nexus objects in the polar distorted $B$ phase of
  $^3He$}},''\href{https://doi.org/10.1103/PhysRevResearch.2.023263}{ {Phys.
  Rev. Res.} {\bf 2} (2020) no.~2, 023263},
  [\href{https://arxiv.org/abs/2002.07578}{arXiv:2002.07578 [hep-ph]}].

\bibitem{Volovik:2019goo}
G.~E. Volovik, ``{{Composite topological objects in topological
  superfluids}},''\href{https://doi.org/10.1134/S1063776120070146}{ {J. Exp.
  Theor. Phys.} {\bf 131} (2020) no.~1, 11--17},
  [\href{https://arxiv.org/abs/1912.05962}{arXiv:1912.05962 [cond-mat.other]}].

\bibitem{Hiramatsu:2019tua}
T.~Hiramatsu, M.~Ibe, and M.~Suzuki, ``{{New Type of String Solutions with Long
  Range Forces}},''\href{https://doi.org/10.1007/JHEP02(2020)058}{ {JHEP} {\bf
  02} (2020) 058}, [\href{https://arxiv.org/abs/1910.14321}{arXiv:1910.14321
  [hep-ph]}].

\bibitem{Hiramatsu:2020zlp}
T.~Hiramatsu, M.~Ibe, and M.~Suzuki, ``{{Cosmic string in Abelian-Higgs model
  with enhanced symmetry {\textemdash} Implication to the axion domain-wall
  problem}},''\href{https://doi.org/10.1007/JHEP09(2020)054}{ {JHEP} {\bf 09}
  (2020) 054}, [\href{https://arxiv.org/abs/2005.10421}{arXiv:2005.10421
  [hep-ph]}].

\bibitem{Eto:2006pg}
M.~Eto, Y.~Isozumi, M.~Nitta, K.~Ohashi, and N.~Sakai, ``{{Solitons in the
  Higgs phase: The Moduli matrix
  approach}},''\href{https://doi.org/10.1088/0305-4470/39/26/R01}{ {J. Phys. A}
  {\bf 39} (2006) R315--R392},
  [\href{https://arxiv.org/abs/hep-th/0602170}{arXiv:hep-th/0602170}].

\bibitem{Shifman:2007ce}
M.~Shifman and A.~Yung, ``{{Supersymmetric Solitons and How They Help Us
  Understand Non-Abelian Gauge
  Theories}},''\href{https://doi.org/10.1103/RevModPhys.79.1139}{ {Rev. Mod.
  Phys.} {\bf 79} (2007) 1139},
  [\href{https://arxiv.org/abs/hep-th/0703267}{arXiv:hep-th/0703267}].

\bibitem{Eto:2013hoa}
M.~Eto, Y.~Hirono, M.~Nitta, and S.~Yasui, ``{{Vortices and Other Topological
  Solitons in Dense Quark
  Matter}},''\href{https://doi.org/10.1093/ptep/ptt095}{ {PTEP} {\bf 2014}
  (2014) no.~1, 012D01},
  [\href{https://arxiv.org/abs/1308.1535}{arXiv:1308.1535 [hep-ph]}].

\bibitem{Sato:2018nqy}
R.~Sato, F.~Takahashi, and M.~Yamada, ``{{Unified Origin of Axion and Monopole
  Dark Matter, and Solution to the Domain-wall
  Problem}},''\href{https://doi.org/10.1103/PhysRevD.98.043535}{ {Phys. Rev. D}
  {\bf 98} (2018) no.~4, 043535},
  [\href{https://arxiv.org/abs/1805.10533}{arXiv:1805.10533 [hep-ph]}].

\bibitem{Chatterjee:2019rch}
C.~Chatterjee, T.~Higaki, and M.~Nitta, ``{{Note on a solution to domain wall
  problem with the Lazarides-Shafi mechanism in axion dark matter
  models}},''\href{https://doi.org/10.1103/PhysRevD.101.075026}{ {Phys. Rev. D}
  {\bf 101} (2020) no.~7, 075026},
  [\href{https://arxiv.org/abs/1903.11753}{arXiv:1903.11753 [hep-ph]}].

\bibitem{Schwarz:1982ec}
A.~S. Schwarz, ``{Field theories with no local conservation of the electric
  charge},''\href{https://doi.org/10.1016/0550-3213(82)90190-0}{ {Nucl. Phys.
  B} {\bf 208} (1982) 141--158}.

\bibitem{Lu:2023ayc}
Q.~Lu, M.~Reece, and Z.~Sun, ``{{The quality/cosmology tension for a
  post-inflation QCD axion}},''\href{https://doi.org/10.1007/JHEP07(2024)227}{
  {JHEP} {\bf 07} (2024) 227},
  [\href{https://arxiv.org/abs/2312.07650}{arXiv:2312.07650 [hep-ph]}].

\bibitem{Ardu:2020qmo}
M.~Ardu, L.~Di~Luzio, G.~Landini, A.~Strumia, D.~Teresi, and J.-W. Wang,
  ``{{Axion quality from the (anti)symmetric of SU($ \mathcal{N}
  $)}},''\href{https://doi.org/10.1007/JHEP11(2020)090}{ {JHEP} {\bf 11} (2020)
  090}, [\href{https://arxiv.org/abs/2007.12663}{arXiv:2007.12663 [hep-ph]}].

\bibitem{Fujimoto:2020dsa}
Y.~Fujimoto and M.~Nitta, ``{{Non-Abelian Alice strings in two-flavor dense
  QCD}},''\href{https://doi.org/10.1103/PhysRevD.103.054002}{ {Phys. Rev. D}
  {\bf 103} (2021) 054002},
  [\href{https://arxiv.org/abs/2011.09947}{arXiv:2011.09947 [hep-ph]}].

\bibitem{Fujimoto:2021bes}
Y.~Fujimoto and M.~Nitta, ``{{Vortices penetrating two-flavor quark-hadron
  continuity}},''\href{https://doi.org/10.1103/PhysRevD.103.114003}{ {Phys.
  Rev. D} {\bf 103} (2021) no.~11, 114003},
  [\href{https://arxiv.org/abs/2102.12928}{arXiv:2102.12928 [hep-ph]}].

\bibitem{Fujimoto:2021wsr}
Y.~Fujimoto and M.~Nitta, ``{{Topological confinement of vortices in two-flavor
  dense QCD}},''\href{https://doi.org/10.1007/JHEP09(2021)192}{ {JHEP} {\bf 09}
  (2021) 192}, [\href{https://arxiv.org/abs/2103.15185}{arXiv:2103.15185
  [hep-ph]}].

\bibitem{Suzuki:2026xvf}
M.~Suzuki and R.~Yokokura, ``{{Lazarides-Shafi axion models as Dijkgraaf-Witten
  theories}},''\href{https://doi.org/10.1103/hl5s-73lj}{ {Phys. Rev. D} {\bf
  113} (2026) no.~9, L091902},
  [\href{https://arxiv.org/abs/2602.12345}{arXiv:2602.12345 [hep-th]}].

\bibitem{Nitta:2020ggi}
M.~Nitta, ``{{Confinement and moduli locking of Alice strings and
  monopoles}},''\href{https://doi.org/10.1007/JHEP03(2021)276}{ {JHEP} {\bf 03}
  (2021) 276}, [\href{https://arxiv.org/abs/2011.14396}{arXiv:2011.14396
  [hep-th]}].

\bibitem{Leonhardt:2000km}
U.~Leonhardt and G.~E. Volovik, ``{{How to create Alice string (half quantum
  vortex) in a vector Bose-Einstein
  condensate}},''\href{https://doi.org/10.1134/1.1312008}{ {Pisma Zh. Eksp.
  Teor. Fiz.} {\bf 72} (2000) 66--70},
  [\href{https://arxiv.org/abs/cond-mat/0003428}{arXiv:cond-mat/0003428}].

\bibitem{Ruostekoski:2003qx}
J.~Ruostekoski and J.~R. Anglin, ``{{Monopole core instability and Alice rings
  in spinor Bose-Einstein
  condensates}},''\href{https://doi.org/10.1103/PhysRevLett.91.190402}{ {Phys.
  Rev. Lett.} {\bf 91} (2003) 190402},
  [\href{https://arxiv.org/abs/cond-mat/0307651}{arXiv:cond-mat/0307651}].
  [Erratum: Phys.Rev.Lett. 97, 069902 (2006)].

\bibitem{Chatterjee:2017jsi}
C.~Chatterjee and M.~Nitta, ``{{BPS Alice
  strings}},''\href{https://doi.org/10.1007/JHEP09(2017)046}{ {JHEP} {\bf 09}
  (2017) 046}, [\href{https://arxiv.org/abs/1703.08971}{arXiv:1703.08971
  [hep-th]}].

\bibitem{Chatterjee:2017hya}
C.~Chatterjee and M.~Nitta, ``{{The effective action of a BPS Alice
  string}},''\href{https://doi.org/10.1140/epjc/s10052-017-5352-1}{ {Eur. Phys.
  J. C} {\bf 77} (2017) no.~11, 809},
  [\href{https://arxiv.org/abs/1706.10212}{arXiv:1706.10212 [hep-th]}].

\bibitem{Chatterjee:2019zwx}
C.~Chatterjee and M.~Nitta, ``{{Aharonov-Bohm
  defects}},''\href{https://doi.org/10.1103/PhysRevD.101.085002}{ {Phys. Rev.
  D} {\bf 101} (2020) no.~8, 085002},
  [\href{https://arxiv.org/abs/1905.01884}{arXiv:1905.01884 [hep-th]}].

\bibitem{Kim:1979if}
J.~E. Kim, ``{{Weak Interaction Singlet and Strong CP
  Invariance}},''\href{https://doi.org/10.1103/PhysRevLett.43.103}{ {Phys. Rev.
  Lett.} {\bf 43} (1979) 103}.

\bibitem{Shifman:1979if}
M.~A. Shifman, A.~I. Vainshtein, and V.~I. Zakharov, ``{{Can Confinement Ensure
  Natural CP Invariance of Strong
  Interactions?}},''\href{https://doi.org/10.1016/0550-3213(80)90209-6}{ {Nucl.
  Phys. B} {\bf 166} (1980) 493--506}.

\bibitem{Affleck:1980mp}
I.~Affleck, ``{{On Constrained
  Instantons}},''\href{https://doi.org/10.1016/0550-3213(81)90307-2}{ {Nucl.
  Phys. B} {\bf 191} (1981) 429}.

\bibitem{Witten:1979ey}
E.~Witten, ``{{Dyons of Charge e theta/2
  pi}},''\href{https://doi.org/10.1016/0370-2693(79)90838-4}{ {Phys. Lett. B}
  {\bf 86} (1979) 283--287}.

\bibitem{Fischler:1983sc}
W.~Fischler and J.~Preskill, ``{{DYON - AXION
  DYNAMICS}},''\href{https://doi.org/10.1016/0370-2693(83)91260-1}{ {Phys.
  Lett. B} {\bf 125} (1983) 165--170}.

\bibitem{Kawasaki:2015lpf}
M.~Kawasaki, F.~Takahashi, and M.~Yamada, ``{{Suppressing the QCD Axion
  Abundance by Hidden
  Monopoles}},''\href{https://doi.org/10.1016/j.physletb.2015.12.075}{ {Phys.
  Lett. B} {\bf 753} (2016) 677--681},
  [\href{https://arxiv.org/abs/1511.05030}{arXiv:1511.05030 [hep-ph]}].

\bibitem{Polchinski:2005bg}
J.~Polchinski, ``{{Open heterotic
  strings}},''\href{https://doi.org/10.1088/1126-6708/2006/09/082}{ {JHEP} {\bf
  09} (2006) 082},
  [\href{https://arxiv.org/abs/hep-th/0510033}{arXiv:hep-th/0510033}].

\bibitem{Yin:2020dfn}
W.~Yin, ``{{Scale and quality of Peccei-Quinn symmetry and weak gravity
  conjectures}},''\href{https://doi.org/10.1007/JHEP10(2020)032}{ {JHEP} {\bf
  10} (2020) 032}, [\href{https://arxiv.org/abs/2007.13320}{arXiv:2007.13320
  [hep-ph]}].

\bibitem{Georgi:1981pu}
H.~M. Georgi, L.~J. Hall, and M.~B. Wise, ``{{Grand Unified Models With an
  Automatic {Peccei-Quinn}
  Symmetry}},''\href{https://doi.org/10.1016/0550-3213(81)90433-8}{ {Nucl.
  Phys. B} {\bf 192} (1981) 409--416}.

\bibitem{Kamionkowski:1992mf}
M.~Kamionkowski and J.~March-Russell, ``{{Planck scale physics and the
  Peccei-Quinn
  mechanism}},''\href{https://doi.org/10.1016/0370-2693(92)90492-M}{ {Phys.
  Lett. B} {\bf 282} (1992) 137--141},
  [\href{https://arxiv.org/abs/hep-th/9202003}{arXiv:hep-th/9202003}].

\bibitem{Holman:1992us}
R.~Holman, S.~D.~H. Hsu, T.~W. Kephart, E.~W. Kolb, R.~Watkins, and L.~M.
  Widrow, ``{{Solutions to the strong CP problem in a world with
  gravity}},''\href{https://doi.org/10.1016/0370-2693(92)90491-L}{ {Phys. Lett.
  B} {\bf 282} (1992) 132--136},
  [\href{https://arxiv.org/abs/hep-ph/9203206}{arXiv:hep-ph/9203206}].

\bibitem{Barr:1992qq}
S.~M. Barr and D.~Seckel, ``{{Planck scale corrections to axion
  models}},''\href{https://doi.org/10.1103/PhysRevD.46.539}{ {Phys. Rev. D}
  {\bf 46} (1992) 539--549}.

\bibitem{Ghigna:1992iv}
S.~Ghigna, M.~Lusignoli, and M.~Roncadelli, ``{{Instability of the invisible
  axion}},''\href{https://doi.org/10.1016/0370-2693(92)90019-Z}{ {Phys. Lett.
  B} {\bf 283} (1992) 278--281}.

\bibitem{Dine:1992vx}
M.~Dine, ``{{Problems of naturalness: Some lessons from string theory}},'' in
  {{Conference on Topics in Quantum Gravity}}, 7, 1992.
\newblock \href{https://arxiv.org/abs/hep-th/9207045}{arXiv:hep-th/9207045}.

\bibitem{Kallosh:1995hi}
R.~Kallosh, A.~D. Linde, D.~A. Linde, and L.~Susskind, ``{{Gravity and global
  symmetries}},''\href{https://doi.org/10.1103/PhysRevD.52.912}{ {Phys. Rev. D}
  {\bf 52} (1995) 912--935},
  [\href{https://arxiv.org/abs/hep-th/9502069}{arXiv:hep-th/9502069}].

\bibitem{Arnold:1967}
V.~I. Arnol'd, ``{Characteristic class entering in quantization
  conditions},''\href{https://doi.org/10.1007/BF01075861}{ {Functional Analysis
  and Its Applications} {\bf 1} (1967) no.~1, 1--13}.

\bibitem{Benson:2004ue}
K.~M. Benson and T.~Imbo, ``{{Topologically Alice strings and
  monopoles}},''\href{https://doi.org/10.1103/PhysRevD.70.025005}{ {Phys. Rev.
  D} {\bf 70} (2004) 025005},
  [\href{https://arxiv.org/abs/hep-th/0407001}{arXiv:hep-th/0407001}].

\bibitem{Kobayashi:2011xb}
S.~Kobayashi, M.~Kobayashi, Y.~Kawaguchi, M.~Nitta, and M.~Ueda, ``{{Abe
  homotopy classification of topological excitations under the topological
  influence of
  vortices}},''\href{https://doi.org/10.1016/j.nuclphysb.2011.11.003}{ {Nucl.
  Phys. B} {\bf 856} (2012) 577--606},
  [\href{https://arxiv.org/abs/1110.1478}{arXiv:1110.1478 [math-ph]}].

\bibitem{Alford:1990mk}
M.~G. Alford, K.~Benson, S.~R. Coleman, J.~March-Russell, and F.~Wilczek,
  ``{{The Interactions and Excitations of Nonabelian
  Vortices}},''\href{https://doi.org/10.1103/PhysRevLett.64.1632}{ {Phys. Rev.
  Lett.} {\bf 64} (1990) 1632}. [Erratum: Phys.Rev.Lett. 65, 668 (1990)].

\bibitem{Weinberg:2012pjx}
E.~J. Weinberg, {{Classical solutions in quantum field theory}: {Solitons and
  Instantons in High Energy Physics}}.
\newblock Cambridge Monographs on Mathematical Physics. Cambridge University
  Press, 9, 2012.

\end{thebibliography}\endgroup

\end{document}